\documentclass[a4paper,11pt]{article}
\pdfoutput=1
\usepackage{jcappub}
\usepackage[T1]{fontenc}
\usepackage{graphicx}
\usepackage{rotate}
\usepackage{booktabs} 
\usepackage{amsmath, amssymb, amsthm}
\usepackage{amsfonts}
\usepackage{bm}
\usepackage{booktabs}
\usepackage{multirow}
\usepackage{enumerate}
\usepackage{enumitem}
\usepackage{afterpage}
\usepackage{tablefootnote}
\usepackage{geometry}
\usepackage{listings}
\usepackage{xcolor}
\usepackage{fancyhdr}
\usepackage{titlesec}
\usepackage{natbib}
\usepackage{hyperref}

\UseRawInputEncoding

\newcommand{\HI}{H\textsc{i}}
\newcommand{\fNL}{f_{\mathrm{NL}}}

\newcommand{\fsky}{f_{\mathrm{sky}}}

\def\be{\begin{equation}}
\def\ee{\end{equation}}
\def\bea{\begin{eqnarray}}
\def\eea{\end{eqnarray}}

\newcommand{\orcid}[1]{\hspace*{2pt}
    \href{https://orcid.org/#1}{\includegraphics[width=10pt]{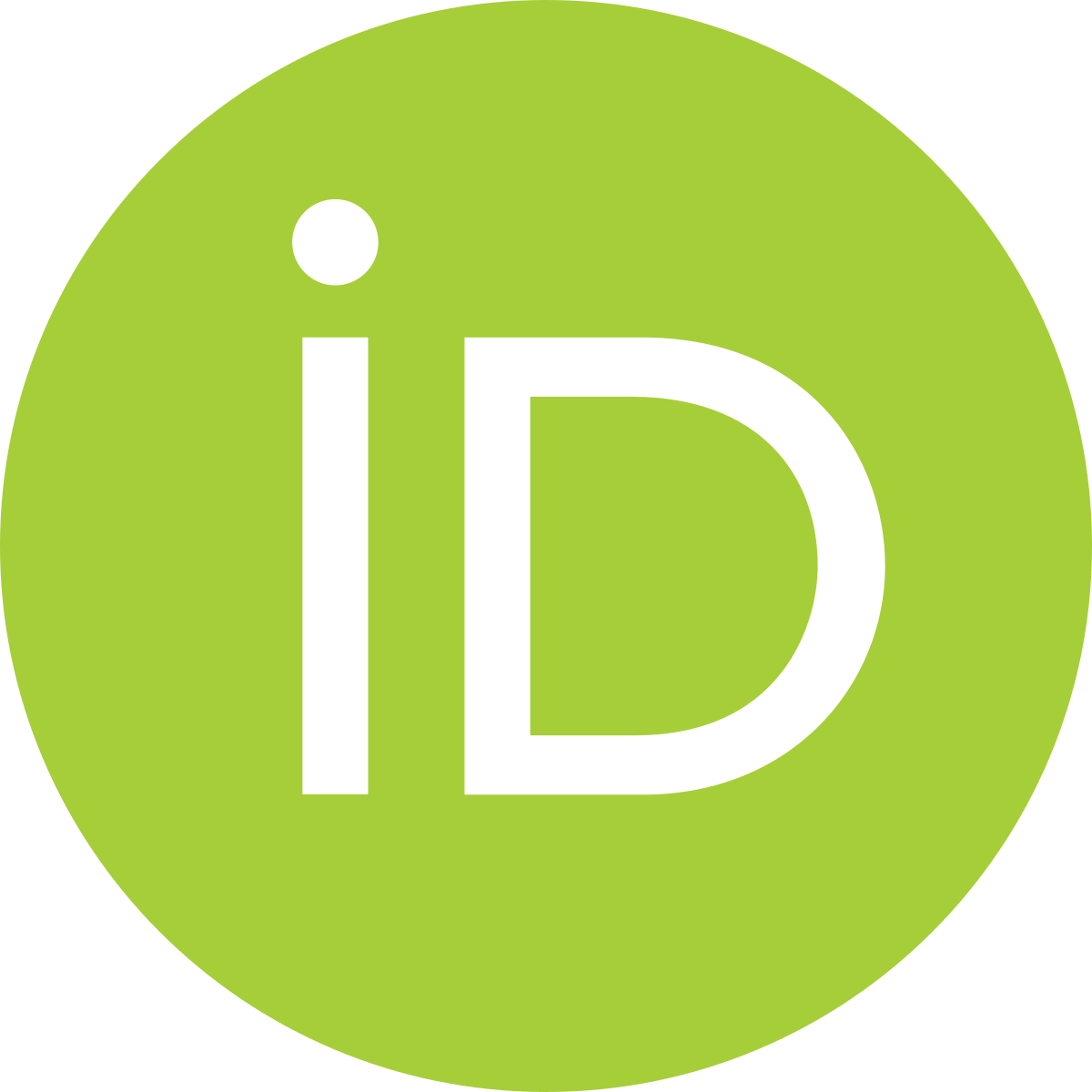}}}

\title{Breaking Nuisance Degeneracies in the High-Redshift Growth Rate with Three-Tracer Power Spectra}

\author{Simthembile Dlamini\orcid{0000-0002-2885-6172}$^{\;1\;2}$}

\affiliation{$^{1}$UNISA Centre for Astrophysics and Space Sciences (UCASS), College of Science, Engineering and Technology, University of South Africa, Corner of Christian de Wet Road and Pioneer Avenue, Florida Park, 1709, Roodepoort, South Africa}
\affiliation{$^{2}$Department of Astronomy, University of Cape Town, Private Bag X3, Rondebosch 7701, South Africa}

\abstract{The growth rate of cosmic structure tests gravity on the largest scales, and
at $z>2$ more of these scales are still linear. Three very different surveys will map
this epoch: MegaMapper with spectroscopic Lyman-break galaxies (LBGs), LSST with
photometric galaxies, and SKA1-MID Band\,1 with single-dish 21\,cm intensity maps. We
ask whether combining all three tells us more than the best of them alone. We forecast
their six auto- and cross-power spectra with the standard Gaussian multi-tracer
covariance. We include the observational effects of each survey, the galaxies that
MegaMapper and LSST share, and the scatter of photometric galaxies between redshift
bins. Where all three surveys overlap, the cross-spectra add less than $1\%$ to the
signal-to-noise ratio. This is because each survey sees different Fourier modes: LSST
loses the modes along the line of sight, SKA1-MID loses the modes across it, and
MegaMapper already measures most of them. The growth rate behaves differently. After
marginalising over the biases, the Alcock--Paczynski parameters and the nuisance terms
of the extended linear model, the three tracers measure $f\sigma_8$ $8$--$16\%$ better
than MegaMapper alone with the full SKA1-MID array, and $4$--$12\%$ better with the
80 SKA dishes that can observe at these redshifts. The gain comes from the
MegaMapper$\times$\HI\ cross-spectrum. On near-radial modes it weights the
redshift-space signal and the MegaMapper nuisance terms differently from the MegaMapper
auto-spectrum, which breaks their degeneracy. Using every part of
the observed volume at $2\leq z\leq5$ constrains the amplitude of $f\sigma_8(z)$ to
$1.33\%$, mostly because of the extra volume rather than the cross-correlations. A
larger gain at these redshifts would need interferometric 21\,cm data or a second dense
spectroscopic sample.}

\keywords{Large-Scale Structure, Multi-Tracer Analysis, Redshift-Space Distortions,
Fisher Forecasts, High-Redshift Surveys, Lyman-Break Galaxies, Photo-$z$ Surveys,
21\,cm Intensity Mapping.}

\emailAdd{simther4111@gmail.com}

\begin{document}
\maketitle
\flushbottom

\section{Introduction}

Peculiar velocities make galaxies appear closer to or further from us than they
really are. This redshift-space distortion (RSD) depends on how fast structure grows,
through the growth rate $f = \mathrm{d}\ln D/\mathrm{d}\ln a$, where $D$ is the linear
growth factor and $a$ the scale factor~\cite{Kaiser:1987qv}. General relativity and
modified gravity predict different growth rates for the same expansion history, so RSD
measurements of $f\sigma_8(z)$ test gravity on cosmological
scales~\cite{Percival:2008sh, Jennings:2010ne}. In practice, the measurement is limited
in three ways. Sample variance sets a floor on the error from the finite number of modes
in a volume. Shot noise and observational systematics add to it~\cite{Pourtsidou:2016dzn}.
And non-linear clustering on small scales forces us to model or discard most of the
modes.

Moving to high redshift helps with the last of these. At $z\gtrsim2$ the non-linear
scale moves to smaller scales, so more modes can be modelled with perturbation theory,
and the comoving volume is large~\cite{Sailer:2021yzm}. Three kinds of survey will map
this epoch in the next decade, and each sees the density field in a different way:
{\sloppy
\begin{enumerate}[label=(\roman*)]
    \item \textbf{MegaMapper}, a proposed spectroscopic survey of Lyman-break galaxies
    (LBGs) at $2 < z < 5$ over ${\sim}\,14{,}000\,\mathrm{deg}^2$~\cite{Schlegel:2022vrv}.
    It measures precise redshifts, so it sees modes in every direction. The MegaMapper
    concept has since been folded into the Stage-5 Spectroscopic Experiment
    (Spec-S5)~\cite{SpecS5:2025wp}, which plans two 6-m telescopes with a combined
    footprint that covers both hemispheres. We keep the published MegaMapper specifications
    as a stand-in for its high-redshift LBG sample. Its density and footprint may differ.
    \item \textbf{LSST}, deep optical imaging of a large photometric galaxy
    sample~\cite{LSST:2008ijt}. Its photometric redshifts smear galaxies along the line of
    sight, so it sees mostly transverse modes.
    \item \textbf{SKA1-MID Band\,1}, 21\,cm intensity mapping of neutral hydrogen (\HI) over
    $350$--$1050\,\mathrm{MHz}$ ($0.35 \lesssim z \lesssim 3.06$) and
    $20{,}000\,\mathrm{deg}^2$~\cite{MeerKLASS:2017vgf, SKA:2018ckk}. Its frequency
    resolution is excellent, but in single-dish mode its beam is several degrees wide, so
    it sees mostly radial modes.
\end{enumerate}
\par}
In other words, the three surveys have complementary transfer functions. This makes it
natural to combine them and ask how much the combination gains over its best single
tracer.

The tool for this question is the multi-tracer technique. Seljak~\cite{Seljak:2008xr}
and McDonald \& Seljak~\cite{McDonald:2008sh} showed that two tracers with different
biases, measured in the same volume, can cancel sample variance in ratios of their
clustering. The idea has since been developed for RSD and primordial
non-Gaussianity~\cite{Hamaus:2012ap, Abramo:2013awa, Fonseca:2015laa, Camera:2016cpr,
Barreira:2023rxn, Jolicoeur:2023tcu, Dlamini:2023afk}. The gain is large only when the
tracers measure the same Fourier modes with a high signal-to-noise ratio and respond
differently to the parameter of interest. When these conditions are not met, the gain
can be small. The Gaussian Fisher formalism for any number of tracers is well
established~\cite{White:2008jy, Abramo:2011ph, Karagiannis:2023lsj}, but most forecasts
combine only two tracers. Ballardini et al.~\cite{Ballardini:2019wxj, Ballardini:2021frp}
combined two galaxy surveys with CMB lensing. At the redshifts of interest here, Kopana
et al.~\cite{Kopana:2023uew, Kopana:2024qqq} combined LBGs or photometric galaxies with
21\,cm intensity maps, and Ebina \& White~\cite{Ebina:2024zbh} combined LBGs with
Lyman-$\alpha$ emitters and CMB lensing. To our knowledge, no study has combined LBG
spectroscopy, photometric imaging and single-dish 21\,cm intensity mapping.

\subsection*{This paper}

We apply the standard Gaussian multi-tracer covariance to these three tracers. We include
the observational transfer functions (photo-$z$ damping, the primary beam and the
foreground filter), the cross shot noise of the galaxies that MegaMapper and LSST share,
and the leakage of photometric galaxies between redshift bins. The number densities and
biases of the two galaxy samples are chosen so that one is consistently a subset of the
other. Because the three surveys differ in footprint and redshift range, we also split the
observed volume into cells in sky and redshift, so that every region contributes through
the tracers that are actually present there. This decomposition, rather than the
covariance itself, is the methodological addition of this work. Our central results are:
\begin{enumerate}[label=(\roman*)]
    \item \textbf{The cross-spectra add almost no signal-to-noise.} Where all three surveys
    overlap ($10{,}000\,\mathrm{deg}^2$, $2\leq z\leq3$), the SNR is $\approx1{,}060$, and
    the cross-spectra add at most $0.8\%$ to $\mathrm{SNR}^2$ (Table~\ref{tab:snr}).
    \item \textbf{The growth rate still benefits.} After marginalising over all nuisance
    parameters, the three tracers measure $f\sigma_8$ to $3.5$--$5.5\%$ per
    $\Delta z = 0.2$ bin, $8$--$16\%$ better than MegaMapper alone
    (Table~\ref{tab:fsigma8}). The gain comes from the MegaMapper$\times$\HI\
    cross-spectrum (Table~\ref{tab:gain}). With the 80 SKA dishes whose receivers
    cover $2\leq z\leq3$, it is $4$--$12\%$ per bin.
    \item \textbf{The full volume helps more than the cross-correlations.} Using every cell
    at $2\leq z\leq5$ gives $\sigma(A)/A = 1.33\%$ on the amplitude of $f\sigma_8(z)$,
    against $1.48\%$ for MegaMapper alone and $1.90\%$ in the common volume.
    \item \textbf{The qualitative results are robust} to the modelling choices we test
    (Table~\ref{tab:robust}). The size of the growth-rate gain depends on the \HI\ noise
    on near-radial modes, and so on the number of SKA1-MID dishes and on single-dish
    systematics (Section~\ref{sec:limitations}).
\end{enumerate}
This is a forecast with linear theory and a Gaussian covariance, not a full analysis of
future data. Its aim is to show which combinations of these surveys carry information,
and why.

The paper is organised as follows. Section~\ref{sec:theory} presents the power spectra,
the tracer models, the covariance and the decomposition of the observed volume.
Section~\ref{sec:results} gives the signal-to-noise ratio, the growth-rate forecasts and
their robustness, and compares our MegaMapper forecast with an independent one.
Section~\ref{sec:discussion} explains what limits the three-tracer gain and what would
increase it, and Section~\ref{sec:conclusion} summarises our conclusions.
Appendix~\ref{app:cov} writes out the three-tracer covariance matrix.

\section{Theoretical Background}
\label{sec:theory}

\subsection{Power Spectra}

In this section we set out the observables, the models of the three tracers, and the
covariance that links them. We start with the power spectra. For three tracers
$a,b \in \{1,2,3\}$, the power spectra are defined in the standard
way~\cite{Tegmark:1997rp, Jolicoeur:2023tcu, Karagiannis:2023lsj} by
\begin{equation}
\langle \delta_a(z,\mathbf{k})\, \delta_b^*(z,\mathbf{k}') \rangle
= (2\pi)^3\, P_{ab}(z,\mathbf{k})\, \delta^D(\mathbf{k} - \mathbf{k}'),
\label{eq:Pdef}
\end{equation}
where $\delta_a$ is the density contrast of tracer $a$ in Fourier space and the Dirac
delta function $\delta^D$ expresses statistical homogeneity. This gives three
auto-spectra ($P_{11}$, $P_{22}$, $P_{33}$) and three cross-spectra ($P_{12}$, $P_{13}$,
$P_{23}$). Our first figure of merit is the signal-to-noise ratio (SNR) of the spectra
defined by equation~\eqref{eq:Pdef}, which for several tracers
is~\cite{Jolicoeur:2023tcu, Karagiannis:2023lsj}
\begin{equation}
\left( \frac{S}{N} \right)^2 = \sum_{k,\mu} \mathbf{P}^{T}(k,\mu)\,\mathbf{C}^{-1}(k,\mu)\,\mathbf{P}(k,\mu),
\label{eq:snr}
\end{equation}
where the sum runs over the $(k,\mu)$ bins, $\mathbf{P}$ is the data vector of
equation~\eqref{eq:datavec}, and $\mathbf{C}$ is its Gaussian covariance,
equation~\eqref{eq:cov_general}, including the number of modes in each bin. The SNR
tells us how well the spectra are detected. In the multi-tracer case, the off-diagonal
blocks of $\mathbf{C}^{-1}$ combine the differently biased tracers. This suppresses
sample variance on the modes that several tracers measure with a high signal-to-noise
ratio~\cite{Seljak:2008xr, McDonald:2008sh, Abramo:2013awa}.

\subsection{Multi-Tracer Power Spectrum}

Peculiar velocities move galaxies along the line of sight in redshift space, so the
observed clustering is anisotropic. On linear scales, the density contrast of tracer
$A$ in Fourier space is~\cite{Kaiser:1987qv}
\begin{equation}
\delta_A(z, \mathbf{k}) = \left[b_A(z) + f(z)\mu^2\right] \delta(z, \mathbf{k}),
\label{eq:kaiser}
\end{equation}
where $b_A(z)$ is the linear bias, $f(z)$ is the growth rate, and $\mu$ is the cosine
of the angle between $\mathbf{k}$ and the line of sight. This is the Kaiser effect. It
boosts the clustering along the line of sight, and the size of the boost measures $f$.
Each survey then modifies this field in its own way, as we now describe.

\subsubsection*{Photo-$z$ radial damping (LSST tracer)}

A photometric redshift places each LSST galaxy at the wrong distance by a random amount.
This smears the field along the line of sight. Following Seo \& Eisenstein~\cite{Seo:2003pu},
we model it by multiplying each Fourier mode of the LSST field by a Gaussian,
\begin{equation}
\delta_{\mathrm{LSST}}(z,\mathbf{k})
    \;\longrightarrow\;
    \delta_{\mathrm{LSST}}(z,\mathbf{k})\,
    \exp\!\left[-\tfrac{1}{2}(k_\parallel\,\sigma_r)^2\right],
\label{eq:pz_smear}
\end{equation}
where the comoving smearing length is~\cite{Seo:2003pu, Alonso:2015sfa}
\begin{equation}
\sigma_r(z) = \frac{c\,\sigma_z(z)}{H(z)}, \qquad
\sigma_z(z) = \sigma_{z,0}(1+z).
\label{eq:sigr}
\end{equation}
We take $\sigma_{z,0}=0.05$. This is the LSST photometric-redshift
requirement~\cite{LSST:2008ijt} and the value assumed for the source sample of the LSST
DESC Science Requirements Document (SRD)~\cite{LSSTDarkEnergyScience:2018jkl}. The SRD
lens sample assumes $0.03$ at $z \lesssim 1.2$, which would be optimistic at $z>2$. At
$z=2.5$, where $H\approx 250\,\mathrm{km\,s^{-1}\,Mpc^{-1}}$, this gives
$\sigma_r \approx 210\,\mathrm{Mpc}$ ($\approx 140\,h^{-1}\mathrm{Mpc}$). Radial modes
with $k_\parallel \gtrsim \sigma_r^{-1} \approx 7\times10^{-3}\,h\,\mathrm{Mpc}^{-1}$ are
therefore suppressed. In other words, at these redshifts LSST is effectively a
two-dimensional (transverse) probe. Because $\sigma_r$ is about the depth of our
redshift bins, LSST galaxies also scatter between bins. We treat this leakage
explicitly below. Note that this damping scale is similar to the foreground scale
$k_\mathrm{fg}$ of the intensity map (equation~\ref{eq:kfg}). The two effects have
different physical causes, however, and we model them with separate transfer functions
(equation~\ref{eq:DA}).

\subsubsection*{21\,cm Intensity Mapping: Beam and Foreground Effects}

Two observational effects change the power spectrum that an \HI\ intensity map such as
SKA1-MID Band\,1 measures: the limited angular resolution and the foreground
contamination.

\textbf{Radio telescope beam.} A single dish cannot resolve structure smaller than its
beam. This removes power on small transverse scales, i.e.\ at large
$k_\perp = \sqrt{1-\mu^2}\,k$. We model it with a Gaussian beam~\cite{Bull:2015lja,
Bull:2014rha},
\begin{equation}
D_{\mathrm{beam}}(z, k, \mu) = \exp\!\left[-\frac{(1-\mu^2)k^2 r(z)^2 \theta_b(z)^2}{16\ln 2}\right],
\quad \theta_b(z) = 1.22\,\frac{\lambda_{21}(1+z)}{D_{\mathrm{dish}}},
\label{eq:beam}
\end{equation}
where $\lambda_{21} = 21\,\mathrm{cm}$ is the rest-frame \HI\ wavelength,
$D_{\mathrm{dish}} = 15\,\mathrm{m}$ is the dish diameter, and $r(z)$ is the comoving
distance. For SKA1-MID Band\,1, the beam width (FWHM) grows from
$\theta_b \approx 2.9^{\circ}$ at $z=2$ to $\approx 3.9^{\circ}$ at $z=3$, i.e.\ a comoving
FWHM of $\approx180$--$300\,h^{-1}\mathrm{Mpc}$ and a Gaussian dispersion
$\sigma_\mathrm{beam} = r\theta_b/\sqrt{8\ln2} \approx 80$--$130\,h^{-1}\mathrm{Mpc}$. The
beam suppresses the \HI\ auto-spectrum tenfold at
$k_\perp \approx 0.012$--$0.020\,h\,\mathrm{Mpc}^{-1}$, and removes almost all transverse
modes with $k_\perp \gtrsim 0.03\,h\,\mathrm{Mpc}^{-1}$. In single-dish
mode, only near-radial ($\mu\approx1$) modes survive.

\begin{figure}[!ht]
\centering
\includegraphics[width=0.62\textwidth]{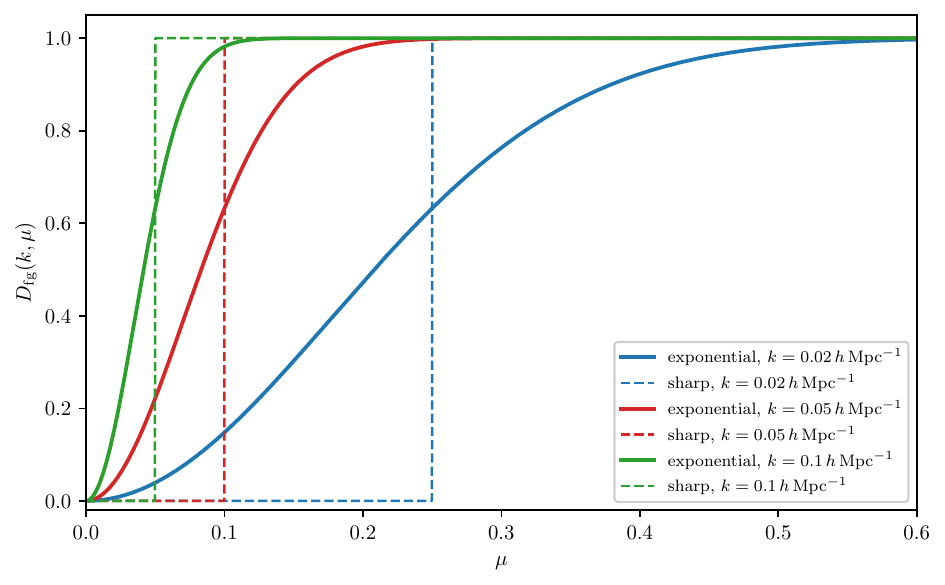}
\caption{Exponential foreground filter of equation~\eqref{eq:fg_exp} (solid) and a sharp
cut $k_\parallel > k_\mathrm{fg}$ (dashed) as functions of $\mu$, the cosine of the
angle to the line of sight, at $k = 0.02$, $0.05$ and $0.1\,h\,\mathrm{Mpc}^{-1}$, for
$k_\mathrm{fg} = 5 \times 10^{-3}\,h\,\mathrm{Mpc}^{-1}$. The exponential filter rolls on
smoothly over the range where the sharp cut jumps from zero to one.}
\label{fig:foreground_filter_comparison}
\end{figure}

\textbf{Foreground contamination.} Radio foregrounds (Galactic synchrotron and free-free
emission, and extragalactic point sources) are orders of magnitude brighter than the
\HI\ signal. They are smooth in frequency, so they contaminate the modes with small
$k_\parallel = \mu k$, i.e.\ large radial scales. A full treatment needs simulations of
foreground cleaning~\cite{Cunnington:2020wdu, Spinelli:2021emp}. For a Fisher forecast,
we instead use foreground avoidance: we remove the contaminated Fourier
modes~\cite{Jolicoeur:2023tcu} with an exponential filter~\cite{Jolicoeur:2023tcu,
Bernal:2019jdo, Cunnington:2022ryj},
\begin{equation}
D_{\mathrm{fg}}(k,\mu) = 1 - \exp\!\left[-\left(\frac{\mu k}{k_{\mathrm{fg}}}\right)^2\right],
\label{eq:fg_exp}
\end{equation}
where $k_{\mathrm{fg}}$ is the foreground scale. We adopt the value used in recent
forecasts~\cite{Jolicoeur:2023tcu, Bernal:2018myq, Kopana:2024qqq},
\begin{equation}
k_\mathrm{fg}=5\times10^{-3}\,h\,\mathrm{Mpc}^{-1},
\label{eq:kfg}
\end{equation}
and regard $k_\mathrm{fg} = 0.01\,h\,\mathrm{Mpc}^{-1}$ as a less optimistic choice. The
filter removes modes with $k_\parallel \lesssim k_{\mathrm{fg}}$ smoothly, without a
sharp cut. In $(k,\mu)$ space it removes a wedge near $\mu \approx 0$, and it has almost
no effect for $|{\mu k}| \gtrsim 3k_{\mathrm{fg}}$. Other studies use a sharp cut
$k_\parallel > k_{\mathrm{fg}}$, i.e.\ $|\mu| > k_{\mathrm{fg}}/k$ at fixed
$k$~\cite{Kopana:2024qqq}. Figure~\ref{fig:foreground_filter_comparison} compares the
two. We use the exponential form for consistency with recent multi-tracer
forecasts~\cite{Jolicoeur:2023tcu}. The choice matters little here, because the \HI\
information that we find useful sits at $k_\parallel \gg k_\mathrm{fg}$. We test values
of $k_\mathrm{fg}$ up to four times the fiducial one in Section~\ref{sec:robustness}.

\subsubsection*{Modified power spectra}

The beam and the foreground filter act on the \HI\ field, so they change the \HI\ power
spectra~\cite{Bull:2014rha, Viljoen:2020efi, Jolicoeur:2023tcu}. In the \HI\
auto-spectrum both factors enter squared,
\begin{equation}
P^{\mathrm{obs}}_{\mathrm{HH}}(z,k,\mu) =
\left[D_{\mathrm{fg}}(k,\mu)\right]^2
\left[D_{\mathrm{beam}}(z,k,\mu)\right]^2
P_{\mathrm{HH}}(z,k,\mu),
\label{eq:PHH_obs}
\end{equation}
where $P_{\mathrm{HH}}$ is the underlying \HI\ power spectrum, given by
equation~\eqref{eq:PAB} with $A=B=\mathrm{HI}$~\cite{Castorina:2016bfm,
Villaescusa-Navarro:2018vsg}. In the cross-spectra with the galaxy tracers (MegaMapper or
LSST), each factor enters only once, because only the \HI\ field is affected by the beam
and the radio foregrounds~\cite{Viljoen:2020efi, Casas:2022vik}:
\begin{equation}
P^{\mathrm{obs}}_{g,\mathrm{HI}}(z,k,\mu) =
D_{\mathrm{fg}}(k,\mu)\,
D_{\mathrm{beam}}(z,k,\mu)\,
P_{g,\mathrm{HI}}(z,k,\mu).
\label{eq:PgHI_obs}
\end{equation}
The measured spectra also contain noise, so the total observed spectrum is
\begin{equation}
\widetilde{P}_{AB} = P_{AB}^{\mathrm{obs}} + P_{\mathrm{noise},AB}.
\label{eq:Ptilde_def}
\end{equation}
Throughout this paper, $\widetilde{P}_{AB}$ denotes this total, including noise.
Equations~\eqref{eq:PHH_obs} and~\eqref{eq:PgHI_obs} give its cosmological part. We add
the noise terms when we build the covariance in Section~\ref{sec:fisher}.

\subsubsection*{Generalised power spectrum with transfer functions}

We can now write all six spectra in one form. Combining the Kaiser term of
equation~\eqref{eq:kaiser} with the photo-$z$ damping (LSST) and with the beam and
foreground filter (SKA1-MID Band\,1), the power spectrum of a pair of tracers
is~\cite{Viljoen:2020efi, Jolicoeur:2023tcu, Kopana:2024qqq}
\begin{equation}
P_{AB}(z, k, \mu)
    = D_A(k,\mu)\,D_B(k,\mu)\,\bigl[b_A(z) + f(z)\mu^2\bigr]\bigl[b_B(z) + f(z)\mu^2\bigr]\,P_m(z,k),
    \quad A,B \in \{1,2,3\},
\label{eq:PAB}
\end{equation}
where the transfer function of each tracer combines
equations~\eqref{eq:pz_smear}, \eqref{eq:beam} and~\eqref{eq:fg_exp}~\cite{Seo:2003pu,
Bull:2014rha, Kopana:2024qqq}:
\begin{equation}
D_A(k,\mu) = D_\mathrm{FoG}(z,k,\mu)\times
\begin{cases}
\exp\!\left[-\tfrac{1}{2}(k\mu\,\sigma_{r,A})^2\right]
    & \text{if $A$ is LSST (photometric),} \\[6pt]
D_{\mathrm{fg}}(k,\mu)\,D_{\mathrm{beam}}(z,k,\mu)
    & \text{if $A$ is SKA1-MID Band\,1 (\HI\ IM),} \\[6pt]
1   & \text{if $A$ is MegaMapper (spectroscopic).}
\end{cases}
\label{eq:DA}
\end{equation}
Here $\sigma_{r,A}$ is the photo-$z$ smearing length of equation~\eqref{eq:sigr}, and
$D_{\mathrm{fg}}$ and $D_{\mathrm{beam}}$ are given by equations~\eqref{eq:fg_exp}
and~\eqref{eq:beam}. The Gaussian factor~\cite{Peacock:1993xg, Viljoen:2020efi}
\begin{equation}
D_\mathrm{FoG}(z,k,\mu) = \exp\!\left[-\tfrac{1}{2}\,k^2\mu^2\sigma_p^2(z)\right],
\qquad \sigma_p(z) = \frac{\sigma_v\,(1+z)}{H(z)},
\label{eq:fog}
\end{equation}
models the Fingers-of-God suppression on small scales, which is common to all tracers.
We take a pairwise velocity dispersion $\sigma_v = 300\,\mathrm{km\,s^{-1}}$, which gives
$\sigma_p \approx 2.8\,h^{-1}\mathrm{Mpc}$ at $z=2.5$. We compute the linear matter power
spectrum $P_m(z,k)$, the growth rate $f(z)$, the growth factor $D(z)$ and $\sigma_8(z)$
with the Boltzmann code CLASS~\cite{Lesgourgues:2011re, Blas:2011rf}, for the flat Planck
2018 cosmology~\cite{Planck:2018vyg} ($\Omega_m = 0.315$, $\Omega_b = 0.049$,
$h = 0.674$, $n_s = 0.965$, $\sigma_8 = 0.811$).

Because the photo-$z$, beam and foreground factors all depend on both $k$ and $\mu$, the
power spectrum does not split into a function of $k$ times a function of $\mu$. We
therefore compute the Fisher matrix on the full two-dimensional $(k,\mu)$ grid, not on
Legendre multipoles. The photo-$z$ kernel confines the LSST information to
$|\mu| \lesssim (k\sigma_r)^{-1}$. The beam confines the SKA1-MID information to
$1-\mu^2 \lesssim (k \sigma_\mathrm{beam})^{-2}$, where $\sigma_\mathrm{beam}\approx100\,h^{-1}\mathrm{Mpc}$
is the comoving Gaussian beam dispersion at $z=2.5$. We therefore use $\mu$ bins that are finer near
$\mu=0$ and $|\mu|=1$ (72 bins on $0\leq\mu\leq1$). With these, the forecasts converge
to better than $0.5\%$.

It helps to see which spectra keep which modes. In the LSST auto-spectrum $P_{22}$ the
photo-$z$ damping enters squared, so almost no radial information is left. In the
SKA1-MID auto-spectrum $P_{33}$ the filter and beam enter as
$D_{\mathrm{fg}}^2 D_{\mathrm{beam}}^2$, which removes the large radial scales and the
small transverse scales. In the cross-spectra $P_{12}$ (MegaMapper$\times$LSST), $P_{13}$
(MegaMapper$\times$SKA1-MID) and $P_{23}$ (LSST$\times$SKA1-MID), each transfer function
appears only once. $P_{12}$ therefore keeps more line-of-sight information than $P_{22}$.
$P_{13}$ and $P_{23}$, however, are strongly suppressed by the single-dish beam, which at
$z\sim2$--$3$ leaves only near-radial modes. Two-tracer studies with single-dish
intensity maps found the same~\cite{Viljoen:2020efi, Kopana:2024qqq}. Whether the
remaining cross-correlation signal adds information beyond the auto-spectra is the
question of Section~\ref{sec:results}.

We now describe the bias and noise of each tracer. Table~\ref{tab:tracers} summarises them.

\begin{table}[!ht]
\centering
\caption{Tracer specifications for the MegaMapper $\otimes$
LSST $\otimes$ SKA1-MID Band\,1 combination.}
\label{tab:tracers}
\begin{tabular}{lcccc}
\toprule
Tracer & $z$ & $\bar{n}\;[10^{-3}\,h^3\,\mathrm{Mpc}^{-3}]$ & $b(z)$ & Notes \\
\midrule
\multirow{3}{*}{MegaMapper (LBG)} & 2.0 & $0.973$  & $2.79$ & $m_{\max}=24.5$ \\
                                   & 2.5 & $0.465$  & $3.45$ & $\bar n=\epsilon_\mathrm{eff}\,n_\mathrm{LBG}$, $\epsilon_\mathrm{eff}=0.4$ \\
                                   & 3.0 & $0.227$ & $4.16$ & \\
\midrule
\multirow{3}{*}{LSST (photo-$z$)} & 2.0 & $7.48$ & $2.28$ & $\sigma_{z,0}=0.05$, SRD Y10 \\
                                   & 2.5 & $3.12$  & $2.64$ & $b=b_0/D(z)$, $b_0=0.95$ \\
                                   & 3.0 & $1.27$  & $3.01$ & \\
\midrule
\multirow{3}{*}{SKA1-MID Band\,1 (\HI)} & 2.0 & \dag & $1.23$ & $k_\mathrm{fg}=5\times10^{-3}\,h\,\mathrm{Mpc}^{-1}$ \\
                                         & 2.5 & \dag & $1.43$ & $N_\mathrm{d}=197$, $t_\mathrm{tot}=10{,}000\,\mathrm{h}$ \\
                                         & 3.0 & \dag & $1.66$ & $D_\mathrm{d}=15\,\mathrm{m}$ \\
\bottomrule
\end{tabular}
\smallskip

{\footnotesize $\dag$~A number density does not apply to \HI\ intensity mapping.
Its noise is the thermal noise power spectrum (equation~\ref{eq:Ptherm}).}
\end{table}

\textbf{MegaMapper (LBG).} We use the bias model of refs.~\cite{Wilson:2019brt,
Sailer:2021yzm, Rossiter:2024tvi, Kopana:2023uew}. In this model, the bias of LBGs
brighter than apparent magnitude $m$ is linear in $m$ and quadratic in $1+z$:
\begin{equation}
   b_{\rm LBG}(z) = A(m)(1+z) + B(m)(1+z)^2,
\label{eq:bLBG}
\end{equation}
with
\begin{align}
    A(m) = -0.98\,(m-25) + 0.11, \qquad B(m) = 0.12\,(m-25) + 0.17.
\label{eq:Am}
\end{align}
Since $m$ is the limiting magnitude of the sample, we evaluate
equations~\eqref{eq:bLBG} and~\eqref{eq:Am} at the MegaMapper limit, $m = 24.5$. The first term of
equation~\eqref{eq:bLBG} describes stable clustering. The second describes the steeper
growth of the bias with redshift that the magnitude limit imposes.

\textbf{LSST (photo-$z$).} For the LSST bias we use the model of the LSST DESC
SRD~\cite{LSSTDarkEnergyScience:2018jkl, Alonso:2015sfa, Weinberg:2002rm},
\begin{equation}
    b_{\mathrm{LSST}}(z) = \frac{b_0}{D(z)}, \quad b_0 = 0.95,
\label{eq:bLSST}
\end{equation}
where $D(z)$ is the linear growth factor, normalised so that $D(0) = 1$. This is the
bias of the SRD photometric (lens) sample. We take the number density from the same source below,
so that the bias and the density describe the same sample.

\textbf{SKA1-MID Band\,1 (\HI).} We use the quadratic \HI\ bias of
refs.~\cite{MeerKLASS:2017vgf, SKA:2018ckk, Villaescusa-Navarro:2018vsg, Pourtsidou:2017era,
Sinde:2026adb}, which is based on the halo model of Santos et al.~\cite{Santos:2015gra}:
\begin{equation}
    b_{\mathrm{HI}}(z) = 0.67 + 0.18\,z + 0.05\,z^{2}.
\label{eq:bHI}
\end{equation}
The noise of the intensity map comes from the receivers and the sky, not from
discrete sources. It depends on the sky temperature, the survey design and the number of
dishes. In single-dish mode, its power spectrum is~\cite{Barreira:2020kvh,
Barreira:2021dpt, Villaescusa-Navarro:2018vsg, Cunnington:2022ryj, Fonseca:2019qek,
Castorina:2016bfm, Bull:2014rha, Jolicoeur:2020eup, MeerKLASS:2017vgf}
\begin{equation}
P_{\mathrm{HH}}^{\mathrm{therm}}(z) \;=\;
\frac{\Omega_{\mathrm{sky}}}{2\nu_{21}t_{\mathrm{tot}}}\,
\frac{(1+z)r(z)^{2}}{\bar{\mathcal{H}}(z)}\,
\bigg[\frac{T_{\mathrm{sys}}(z)}{\bar T_{\mathrm{HI}}(z)}\bigg]^{2}\,\frac{1}{N_{d}},
\label{eq:Ptherm}
\end{equation}
where $\nu_{21} = 1420$\,MHz is the rest-frame frequency of the 21\,cm line and
$\bar{\mathcal{H}}(z) = H(z)/[(1+z)c]$ is the conformal Hubble rate. The factor
$(1+z)r^2/\bar{\mathcal{H}} = r^2\,c(1+z)^2/H$ is the comoving volume per unit solid angle
and unit frequency, times $\nu_{21}$. We take a total observing time
$t_{\mathrm{tot}} = 10{,}000$\,h and $N_{d} = 197$ dishes of diameter $D_{d} = 15$\,m.
This is the SKA1-MID design baseline (array assembly AA4) assumed in the Red
Book~\cite{SKA:2018ckk}. Note that the array now being built, AA$^*$, has 144 dishes: 80
new 15-m SKA dishes and the 64 13.5-m MeerKAT dishes~\cite{SKAO:2023staged}. The current
MeerKAT receivers do not cover $350$--$475\,\mathrm{MHz}$, i.e.\ $2\leq z\leq3$. Their
lowest band starts at $580\,\mathrm{MHz}$, so the MeerKAT dishes contribute only at
$z\lesssim1.45$. At $2\leq z\leq3$ the array that can observe in the next decade is
therefore the 80 SKA dishes. We keep the design baseline as our fiducial, for comparison
with earlier forecasts, and give the $N_d = 80$ (and $N_d=144$) results alongside it in
Section~\ref{sec:robustness}. The
thermal noise scales as $1/N_d$. The system temperature is modelled
as~\cite{SKA:2018ckk, CosmicVisions21cm:2018rfq}:
\begin{equation}
T_{\mathrm{sys}}(z) \;=\; T_{d}(z) + T_{\mathrm{sky}}(z)
\;=\; T_{d}(z) + 2.7\,\mathrm{K}
+ 25\left[\frac{408\,\mathrm{MHz}\,(1+z)}{1420\,\mathrm{MHz}}\right]^{2.75}\mathrm{K},
\label{eq:Tsys}
\end{equation}
where the last term is the Galactic synchrotron temperature,
$25\,\mathrm{K}\,(408\,\mathrm{MHz}/\nu)^{2.75}$, at the observed frequency
$\nu = \nu_{21}/(1+z)$. $T_{d}$ is the receiver temperature. We take a constant $20$\,K,
slightly above the SKA1-MID Band\,1 receiver model of ref.~\cite{SKA:2018ckk}
($\approx 18$--$20$\,K over the band).

For the mean \HI\ brightness temperature we use the fit
of refs.~\cite{Santos:2015gra, Santos:2015hra, SKA:2018ckk},
\begin{equation}
\bar T_{\mathrm{HI}}(z) \;=\; 0.0559 + 0.2324\,z - 0.0241\,z^{2}\ \mathrm{mK}.
\label{eq:TH}
\end{equation}

We now turn to the number densities of the two galaxy samples. For the LBGs, we need to
separate two things: all galaxies brighter than $m=24.5$, and the subset for which
MegaMapper obtains a redshift. The density of all $m<24.5$ LBGs follows
refs.~\cite{Kopana:2023uew, Ferraro:2019uce},
\begin{equation}
n_\mathrm{LBG}(z) = \left(2.43 - 2.21\, z + 0.773\, z^2 - 0.122\, z^3 + 0.00733\, z^4\right) \times 10^{-2}\, h^3\, \mathrm{Mpc}^{-3},
\label{eq:nLBG}
\end{equation}
This lies within $\approx20\%$ of the integral of the measured $z\sim2$--$3$ UV
luminosity function~\cite{Reddy:2008uw} down to $m=24.5$. MegaMapper will not obtain a
redshift for every one of these galaxies. Sailer et al.~\cite{Sailer:2021yzm} found that
the fiducial MegaMapper sample of ref.~\cite{Ferraro:2019uce} corresponds to a fraction
$\bar n/n_\mathrm{LBG} \approx 0.4$ at $z<4$ and $\approx 0.9$ at $4<z<5$, where more of
the LBGs have strong Lyman-$\alpha$ emission (their figure~4). Following their
characterisation~\cite{Sailer:2021yzm, Ferraro:2019uce}, we therefore take
\begin{equation}
\bar n_\mathrm{MM}(z) = \epsilon_\mathrm{eff}(z)\, n_\mathrm{LBG}(z), \qquad
\epsilon_\mathrm{eff}(z) = \begin{cases} 0.4, & z \leq 3.5,\\ 0.4 + 0.5\,(z-3.5), & 3.5 < z < 4.5,\\ 0.9, & z \geq 4.5,\end{cases}
\label{eq:nMM}
\end{equation}
where the linear ramp between $z=3.5$ and $4.5$ is our own choice. It avoids an
unphysical jump at $z=4$, and changes no result at $z\leq3.5$.

For the LSST photometric sample, we use the Y10 lens sample of the LSST DESC
SRD~\cite{LSSTDarkEnergyScience:2018jkl}, $\mathrm{d}N/\mathrm{d}z\,\mathrm{d}\Omega
\propto z^2 \exp[-(z/z_0)^{\alpha}]$ with $z_0 = 0.28$, $\alpha = 0.90$ and
$48\,\mathrm{arcmin}^{-2}$ in total. This parametric form was fitted mainly to
$z\lesssim1.5$, so at $2\leq z\leq3$ we use its tail, which is less well constrained. We
convert it to a comoving density,
$\bar n_\mathrm{LSST}(z) = (\mathrm{d}N/\mathrm{d}z\,\mathrm{d}\Omega)\,H(z)/[c\,r(z)^2]$.
Table~\ref{tab:ng} lists the three densities for $2\leq z\leq3$.

The two galaxy samples are not independent. MegaMapper selects its targets from
LSST-depth imaging, so its LBGs are a subset of the LSST sample, and our models must
respect this. They do. First, at every redshift
$\bar n_\mathrm{LSST} > n_\mathrm{LBG} > \bar n_\mathrm{MM}$ (by factors of $\approx2.7$
and $2.5$ at $z=2.5$). Second, the LSST galaxies outside MegaMapper must have a sensible
bias. We derive the condition here. The LSST overdensity is the number-weighted mean of
its two parts, $\delta_\mathrm{LSST} = [\bar n_\mathrm{MM}\,\delta_\mathrm{MM} +
(\bar n_\mathrm{LSST}-\bar n_\mathrm{MM})\,\delta_\mathrm{rest}]/\bar n_\mathrm{LSST}$, so its
linear bias is the same weighted mean of their biases. For the whole LSST sample to have
the bias of equation~\eqref{eq:bLSST}, the galaxies outside MegaMapper therefore need a
bias
\begin{equation}
b_\mathrm{rest} = \frac{\bar n_\mathrm{LSST}\, b_\mathrm{LSST} - \bar n_\mathrm{MM}\, b_\mathrm{LBG}}
{\bar n_\mathrm{LSST} - \bar n_\mathrm{MM}},
\label{eq:brest}
\end{equation}
which is $2.2$, $2.5$ and $2.7$ at $z = 2.1$, $2.5$ and $2.9$. These values lie below
the LBG bias, as we expect for the fainter galaxies that make up the rest of the sample.
They are still $\approx2.1$ if we count all $m<24.5$ LBGs instead of the MegaMapper
subset.

\begin{table}[!ht]
\centering
\caption{Number densities of all $m<24.5$ LBGs (equation~\ref{eq:nLBG}), of the
MegaMapper spectroscopic sample (equation~\ref{eq:nMM}) and of the LSST photometric
sample (SRD Y10) for $2 \leq z \leq 3$, in units of $10^{-3}\,h^{3}\,\mathrm{Mpc}^{-3}$.}
\label{tab:ng}
\begin{tabular}{c ccc}
\toprule
$z$ & $n_\mathrm{LBG}$ & $\bar n_\mathrm{MM}$ & $\bar n_\mathrm{LSST}$ \\
\midrule
$2.0$ & $2.43$ & $0.973$ & $7.48$ \\
$2.1$ & $2.11$ & $0.843$ & $6.29$ \\
$2.2$ & $1.82$ & $0.728$ & $5.28$ \\
$2.3$ & $1.57$ & $0.628$ & $4.43$ \\
$2.4$ & $1.35$ & $0.541$ & $3.72$ \\
$2.5$ & $1.16$ & $0.465$ & $3.12$ \\
$2.6$ & $1.00$ & $0.401$ & $2.61$ \\
$2.7$ & $0.864$ & $0.346$ & $2.18$ \\
$2.8$ & $0.747$ & $0.299$ & $1.83$ \\
$2.9$ & $0.649$ & $0.260$ & $1.53$ \\
$3.0$ & $0.567$ & $0.227$ & $1.27$ \\
\bottomrule
\end{tabular}
\end{table}

\begin{figure}[!ht]
\centering
\includegraphics[width=\textwidth]{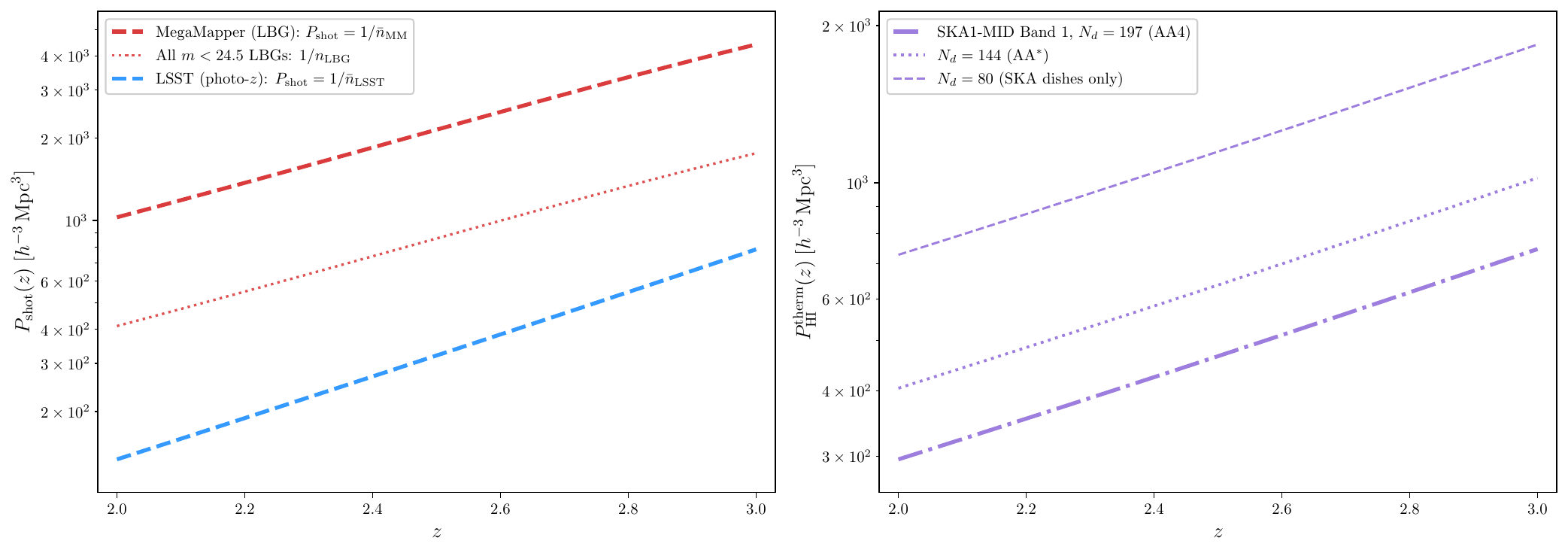}
\caption{Noise power spectra for the three surveys. \textit{Left:} Shot noise for
the MegaMapper spectroscopic sample (red dashed), for all $m<24.5$ LBGs (red dotted,
for reference) and for LSST (blue dashed) over $2 \leq z \leq 3$. \textit{Right:}
Thermal noise for SKA1-MID Band\,1 in single-dish mode for a $20{,}000\,\mathrm{deg}^2$
survey with $N_d = 197$ dishes (fiducial, dot-dashed), $144$ (dotted) and $80$
(dashed).}
\label{fig:noise}
\end{figure}

Figure~\ref{fig:noise} compares the noise of the three tracers. The MegaMapper shot
noise (left panel, red dashed line) rises from
$P_\mathrm{shot} \approx 1.0 \times 10^3\,h^{-3}\,\mathrm{Mpc}^3$ at $z=2.0$ to
$\approx 4.4 \times 10^3\,h^{-3}\,\mathrm{Mpc}^3$ at $z=3.0$, because LBGs become rarer
with redshift. The LSST shot noise (blue dashed line) is lower throughout. It rises from
$\approx 1.3 \times 10^2\,h^{-3}\,\mathrm{Mpc}^3$ at $z=2.0$ to
$\approx 7.8 \times 10^2\,h^{-3}\,\mathrm{Mpc}^3$ at $z=3.0$, as the photometric sample
reaches the tail of its redshift distribution. The SKA1-MID thermal noise for the full
$20{,}000\,\mathrm{deg}^2$ footprint (right panel) rises from
$\approx 3.0 \times 10^2\,h^{-3}\,\mathrm{Mpc}^3$ at $z=2.0$ to
$\approx 7.5 \times 10^2\,h^{-3}\,\mathrm{Mpc}^3$ at $z=3.0$ for $N_d=197$. This is
because the comoving volume per beam and per frequency channel, and the system
temperature (equation~\ref{eq:Tsys}), grow faster than $\bar{T}_{\mathrm{HI}}(z)$
(equation~\ref{eq:TH}).

\begin{table}[!ht]
\centering
\caption{Galaxy bias values and \HI\;brightness temperature $T_\mathrm{HI}$
as functions of redshift ($0 \leq z \leq 3$). MegaMapper values are given only over
its range ($2 \leq z \leq 3$).}
\label{tab:bias_thi}
\begin{tabular}{c cccc}
\hline\hline
$z$ & $b_\mathrm{LBG}$ & $b_\mathrm{LSST}$ & $b_\mathrm{HI}$ & $\bar{T}_\mathrm{HI}$ [mK] \\
\hline
$0.0$ & --     & $0.950$ & $0.670$ & $0.0559$ \\
$0.5$ & --     & $1.24$  & $0.772$ & $0.166$  \\
$1.0$ & --     & $1.57$  & $0.900$ & $0.264$  \\
$1.5$ & --     & $1.92$  & $1.05$  & $0.350$  \\
$2.0$ & $2.79$ & $2.28$  & $1.23$  & $0.424$  \\
$2.5$ & $3.45$ & $2.64$  & $1.43$  & $0.486$  \\
$3.0$ & $4.16$ & $3.01$  & $1.66$  & $0.536$  \\
\hline\hline
\end{tabular}

{\footnotesize Note: entries marked `--' indicate that LBG bias is not applicable
below $z=2$, where MegaMapper has no coverage.}
\end{table}

\begin{figure}[!ht]
    \centering
    \includegraphics[width=\textwidth]{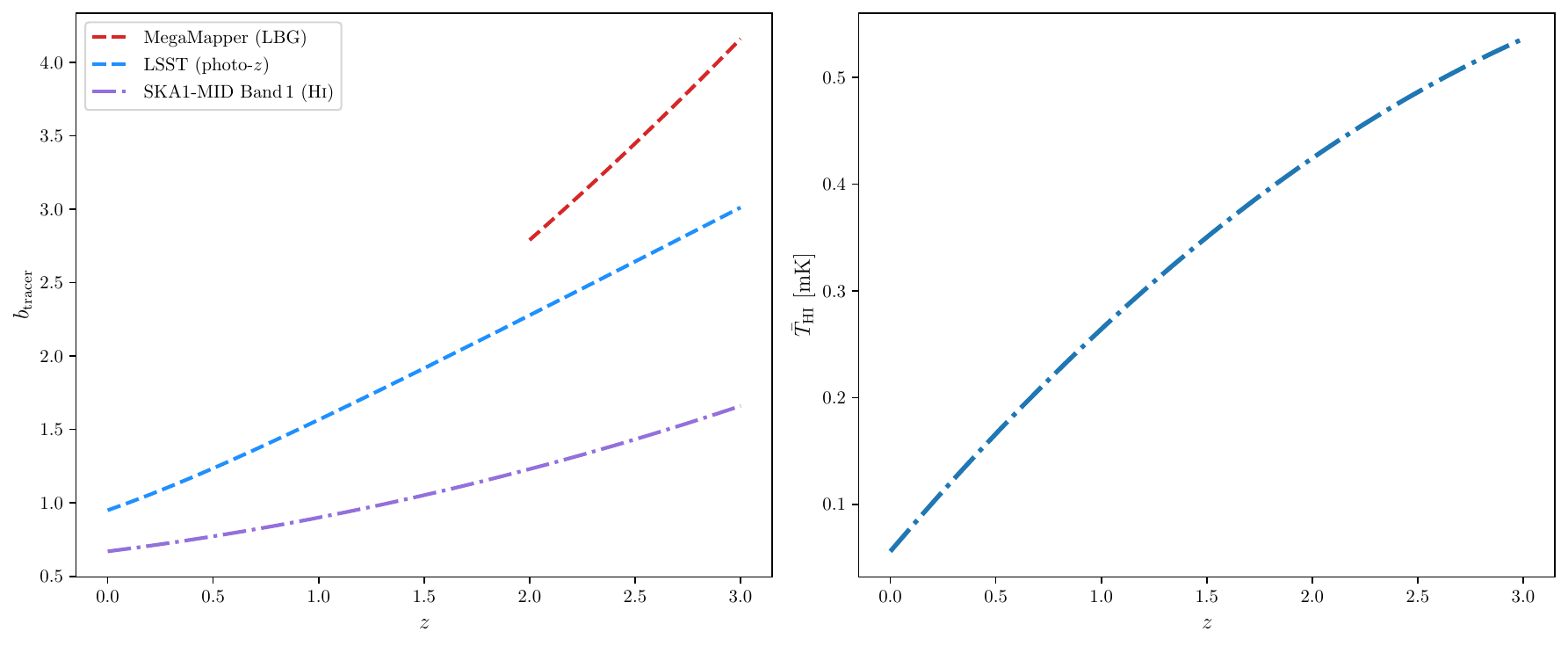}
    \caption{Redshift evolution of tracer biases and \HI\ brightness temperature
        over $0 \leq z \leq 3$ for the three-tracer analysis.
        \textit{Left:} Linear galaxy bias ($b_\mathrm{tracer}(z)$) for each tracer:
        MegaMapper Lyman-break galaxies (LBG; red), LSST photometric galaxies
        (photo-$z$; blue), and SKA1-MID Band\,1 \HI\ intensity mapping (purple).
        \textit{Right:} Mean \HI\ brightness temperature $\bar{T}_{\rm HI}(z)$ for
        SKA1-MID Band\,1.}
    \label{fig:hi_brightness_biases}
\end{figure}

All three biases grow with redshift (Figure~\ref{fig:hi_brightness_biases} and
Table~\ref{tab:bias_thi}), because the objects we see at higher redshift live in rarer,
more massive haloes. The LBG bias grows fastest, from $b_\mathrm{LBG} \approx 2.79$ at
$z=2.0$ to $4.16$ at $z=3.0$, so the LBGs are the most biased tracer throughout. Over
$2 \leq z \leq 3$, the \HI\ bias grows from $b_\mathrm{HI} \approx 1.23$ to $1.66$ and the
LSST bias from $b_\mathrm{LSST} \approx 2.28$ to $3.01$. The mean \HI\ brightness
temperature grows from $\approx 0.056$\,mK at $z = 0$ to $\approx 0.54$\,mK at $z = 3$.
It sets the amplitude of the \HI\ signal relative to the thermal noise.

\paragraph{Consequence for multi-tracer gain.}
The three bias models we adopt (equations~\ref{eq:bLBG}, \ref{eq:bLSST}
and~\ref{eq:bHI}, from refs.~\cite{Wilson:2019brt, LSSTDarkEnergyScience:2018jkl,
Santos:2015gra}) are always ordered as
\begin{equation}
  b_{\rm HI}(z) \;<\; b_{\rm LSST}(z) \;<\; b_{\rm LBG}(z),
  \label{eq:bias_ordering}
\end{equation}
for example $1.43 < 2.64 < 3.45$ at $z=2.5$ (Table~\ref{tab:bias_thi}). SKA1-MID is
therefore the low-bias tracer, LSST the intermediate one and MegaMapper the high-bias
one. This ordering is favourable for multi-tracer constraints on local primordial
non-Gaussianity. The scale-dependent bias, $\Delta b \propto (b-1)\fNL/k^{2}$, is
largest for the most biased tracers, while the low-bias \HI\ field acts as a
sample-variance reference. However, different biases are not enough on their own. The
tracers must also measure the same Fourier modes with a high signal-to-noise ratio. We
show in Section~\ref{sec:results} that the present combination meets this second
condition only on a narrow set of near-radial modes. These modes still improve the
growth-rate constraint. Constraints on $\fNL$ need the largest scales, which we do not
include here, and we leave them for future work.

\subsubsection*{Sky area and overlap}

All three surveys observe from the southern hemisphere. MegaMapper covers
$14{,}000\,\mathrm{deg}^2$ from Las Campanas, LSST ${\sim}\,18{,}000\,\mathrm{deg}^2$ from
Cerro Pach\'on, and SKA1-MID observes from the Karoo. A realistic common area is
$10{,}000$--$12{,}000\,\mathrm{deg}^2$, i.e.\ $\fsky\approx0.24$--$0.29$. For the forecast
in the common footprint, we take $\fsky=0.242$ ($10{,}000\,\mathrm{deg}^2$) for the
three-tracer combination and for every pair, so that the comparisons are fair.

However, the surveys do not coincide on the sky or in redshift, and the regions seen by
only one or two of them also contain information. MegaMapper observes $2 < z < 5$, the
LSST sample $0 < z < 3$, and SKA1-MID Band\,1 ($350$--$1050\,\mathrm{MHz}$)
$0.35 < z < 3.06$. All three overlap in redshift only for $2 \leq z \leq 3$. To use all of
the available information, we therefore split the observed volume into cells in angle
and redshift.

On the sky, we divide the union of the footprints into separate regions $R_S$, labelled
by the set $S\subseteq\{1,2,3\}$ of surveys that cover them. The area seen by exactly
the surveys in $S$ follows from the survey areas $A_a$ and the overlap areas $A_{ab}$ and
$A_{123}$ by inclusion--exclusion, as we define here. For example,
\begin{equation}
A_{R_{\{1\}}} = A_1 - A_{12} - A_{13} + A_{123},
\qquad
A_{R_{\{1,2\}}} = A_{12} - A_{123}.
\label{eq:region_area}
\end{equation}
In redshift, we use bins of nominal width $\Delta z = 0.2$. Their edges include every
survey boundary ($z = 0.35$, $2.0$, $3.0$, $3.06$, $5.0$), so that no bin straddles the
edge of a survey. We evaluate all redshift-dependent quantities at the bin centre. In each
cell, made of a redshift bin $[z_i, z_{i+1}]$ and a sky region $R_S$, we use the tracers
that are present in both angle and redshift. This extends to three tracers the split
into overlapping and non-overlapping regions used in two-tracer
forecasts~\cite{Viljoen:2020efi, Dlamini:2023afk}. We define the set of tracers used in a
cell as
\begin{equation}
S_\mathrm{eff} = S \,\cap\, \bigl\{a : z_{\min,a} \leq z_i,\; z_{i+1} \leq z_{\max,a}\bigr\},
\label{eq:Seff}
\end{equation}
In other words, we use all three tracers where all three are present, the pair where
only two are, and a single tracer elsewhere. In each cell, the data vector contains the
auto- and cross-spectra of the tracers in $S_\mathrm{eff}$, and the covariance is the
matching sub-block of equation~\eqref{eq:cov_general}. The volume $V_s$, the fundamental
mode $k_f$ and the mode count $N_\mathrm{modes}$ are those of the cell itself. We neglect
correlations across cell boundaries (super-sample and edge effects), except for the
photo-$z$ leakage, which we treat below. The cells are then independent, and, as in
earlier forecasts that add overlapping and non-overlapping survey
regions~\cite{Viljoen:2020efi, Dlamini:2023afk}, the total signal-to-noise ratio is the sum
\begin{equation}
\mathrm{SNR}^2_\mathrm{tot} = \sum_{i}\sum_{S} \mathrm{SNR}^2\!\left(R_S,\,[z_i,z_{i+1}]\right).
\label{eq:snr_regions}
\end{equation}
We take $A_1 = 14{,}000\,\mathrm{deg}^2$ (MegaMapper), $A_2 = 18{,}000\,\mathrm{deg}^2$
(LSST) and $A_3 = 20{,}000\,\mathrm{deg}^2$ (SKA1-MID Band\,1), with a triple overlap
$A_{123} = 10{,}000\,\mathrm{deg}^2$. The actual footprint intersections are not yet
known. We therefore assume that no area is shared by exactly two surveys
($A_{ab} = A_{123}$), so that the single-survey regions cover $4{,}000$, $8{,}000$ and
$10{,}000\,\mathrm{deg}^2$. SKA1-MID spends a fixed $t_\mathrm{tot}$ over its whole
footprint, so we evaluate its thermal noise (equation~\ref{eq:Ptherm}) with
$\Omega_\mathrm{sky} = A_3$ in every cell where it is present. Above $z = 3$, the LBG
polynomial of equation~\eqref{eq:nLBG} is no longer valid. There we use the redshift
dependence of the tabulated LBG densities for $m_c = 24.5$~\cite{Kopana:2023uew}, rescaled
by a constant so that $n_\mathrm{LBG}(z)$ is continuous at $z = 3$, and multiply by
$\epsilon_\mathrm{eff}$ as in equation~\eqref{eq:nMM}.

In each cell, we count Fourier modes with the standard continuum
density~\cite{Tegmark:1997rp, White:2008jy}
\begin{equation}
N_\mathrm{modes} = \frac{V_s\,2\pi k^2\,\Delta k\,\Delta\mu}{(2\pi)^3}.
\label{eq:Nmodes}
\end{equation}
A cell of radial depth $L = \chi(z_{i+1}) - \chi(z_i)$ contains line-of-sight modes
only at $k_\parallel = 2\pi n/L$. Modes with $|k_\parallel| < \pi/L$ therefore belong to
the purely transverse ($k_\parallel = 0$) plane, and we evaluate their signal and
covariance at $\mu = 0$ rather than at their nominal $\mu$. This makes sure that we
never use radial modes longer than the cell. Section~\ref{sec:nonoverlap} presents the
resulting contributions.

\subsubsection*{Photo-$z$ leakage between redshift bins}

Treating the cells as independent needs care for LSST, because its photo-$z$ scatter is
about the size of a bin. At $z=2.5$, $\sigma_z = 0.175$ and
$\sigma_r \approx 140\,h^{-1}\mathrm{Mpc}$, while a $\Delta z = 0.2$ bin is
$\approx160\,h^{-1}\mathrm{Mpc}$ deep. In such a thin cell, the photo-$z$ kernel removes
every LSST mode except the $k_\parallel = 0$ plane. In addition, the LSST field in an
observed (photo-$z$) bin $i$ mixes the true density of several bins. Following the
standard treatment of photo-$z$ bins in tomography~\cite{Ma:2005rc,
LSSTDarkEnergyScience:2018jkl}, we write
\begin{equation}
\delta^\mathrm{obs}_{\mathrm{LSST},i} = \sum_j w_{ij}\,\delta_{\mathrm{LSST},j},
\qquad
w_{ij} = \frac{\int_{j}\mathrm{d}z\;\frac{\mathrm{d}N}{\mathrm{d}z}\,p(i\,|\,z)}
{\int\mathrm{d}z\;\frac{\mathrm{d}N}{\mathrm{d}z}\,p(i\,|\,z)},
\label{eq:wij}
\end{equation}
where the integral in the numerator runs over the true redshifts of bin $j$, and
$p(i\,|\,z)$ is the probability that a galaxy at true redshift $z$ has a (Gaussian)
photo-$z$ in bin $i$. In equation~\eqref{eq:wij}, only the part
$w_{ii}\,\delta_{\mathrm{LSST},i}$ is correlated with
the MegaMapper and \HI\ fields of the same cell. Since we neglect correlations between
cells, we treat the galaxies that scatter in from other bins as extra, uncorrelated
power in the LSST auto-spectrum. On the $k_\parallel = 0$ modes of a cell, we therefore
replace the LSST transfer function of equation~\eqref{eq:DA} by $w_{ii}$, and add to the
LSST noise a term that we derive here. The galaxies scattered in from bin $j$ carry the
field $w_{ij}\,\delta_{\mathrm{LSST},j}$, and the bins are independent, so their combined power is
the sum of $w_{ij}^2$ times the LSST power spectrum. On the $k_\parallel=0$ modes this is
\begin{equation}
N^\mathrm{leak}_{22} = \Bigl(\sum_{j\neq i} w_{ij}^2\Bigr)\, b_\mathrm{LSST}^2\,P_m .
\label{eq:Nleak}
\end{equation}
This throws away the information in the cross-bin correlations, so it is conservative.
For $\Delta z = 0.2$ bins at $2\leq z\leq3$, $w_{ii}$ falls from $0.45$ to $0.37$, and
$\sum_{j\neq i}w_{ij}^2 \approx 0.13$--$0.14$. The LSST signal on these modes is therefore
reduced to $w_{ii}^2 \approx 14$--$20\%$ of its value without leakage. Without this
correction, the cells would count the same transverse LSST modes once in every bin. That
would overestimate the LSST information by a factor of order
$\sqrt{2\pi}\,\sigma_r/L \approx 2$. We compare the two treatments in
Section~\ref{sec:robustness}.

\subsection{Fisher matrix and Gaussian covariance}
\label{sec:fisher}

We now combine the spectra into a Fisher forecast. In each redshift bin, the data vector
contains all six spectra, as in earlier multi-tracer forecasts~\cite{Viljoen:2020efi,
Jolicoeur:2023tcu},
\begin{equation}
\label{eq:datavec}
    \mathbf{P} = (P_{11}, P_{12}, P_{13}, P_{22}, P_{23}, P_{33}),
\end{equation}
and the Fisher matrix for parameters $\theta_\alpha$ is~\cite{Tegmark:1997rp,
White:2008jy, Abramo:2011ph}
\begin{equation}
F_{\alpha\beta} = \sum_{k,\mu}
    \partial_\alpha \tilde{\mathbf{P}}^{\rm T}(k,\mu)\,
    \mathbf{C}^{-1}(k,\mu)\,
    \partial_\beta \tilde{\mathbf{P}}(k,\mu),
\label{eq:fisher_general}
\end{equation}
where $\partial_\alpha = \partial/\partial\theta_\alpha$, the sum runs over the full range
$-1\leq\mu\leq1$, and $\tilde{P}_{ab} = P_{ab} + N_{ab}$ is the total observed spectrum of
equation~\eqref{eq:Ptilde_def}, including the noise power $N_{ab}$.
For Gaussian fields, the covariance of any two spectra in a $(k,\mu)$
bin is~\cite{White:2008jy, Abramo:2011ph, Karagiannis:2023lsj}
\begin{equation}
\mathrm{Cov}\left[\tilde{P}_{ab}, \tilde{P}_{cd}\right]
    = \frac{\delta_{k_i k_j}}{N_{\mathrm{modes}}}
      \left[\tilde{P}_{ac}(k_i) \tilde{P}_{bd}(k_i)
            + \tilde{P}_{ad}(k_i) \tilde{P}_{bc}(k_i)\right],
    \qquad N_{\mathrm{modes}} = \frac{V_s V_k}{(2\pi)^3},
\label{eq:cov_general}
\end{equation}
where $V_s$ is the comoving volume of the cell and $V_k = 2\pi k^{2}\Delta k \Delta \mu$.
This expression holds for any number of tracers. For three tracers, it gives the
$[6\times6]$ matrix of equation~\eqref{eq:cov_explicit} in Appendix~\ref{app:cov}. The number of modes counts both
$\pm\mathbf{k}$, so that for a single tracer
$\mathrm{Cov}[\tilde P,\tilde P] = 2\tilde P^2/N_\mathrm{modes}$. The inverse of the
Fisher matrix approximates the parameter covariance. The off-diagonal elements of
$\mathbf{C}$ carry the correlations between tracers, and the multi-tracer gain comes
from them.

The diagonal noise terms are the shot noise $1/\bar n_a$ of the galaxy samples, the
thermal noise of equation~\eqref{eq:Ptherm} for SKA1-MID and, for LSST, also the leakage
term of equation~\eqref{eq:Nleak}. Two galaxy samples also have a cross noise when the same
galaxies appear in both~\cite{White:2008jy}: $N_{ab} = \bar n_{ab}/(\bar n_a \bar n_b)$,
where $\bar n_{ab}$ is the density of the shared galaxies. Since the MegaMapper LBGs are a
subset of the LSST sample (with the consistent biases of equation~\ref{eq:brest}), we take $\bar n_{12} = f_\mathrm{sh}\,\bar n_\mathrm{MM}$, with
$f_\mathrm{sh} = 1$ as fiducial. Substituting this into the cross noise of
White et al.~\cite{White:2008jy} gives $f_\mathrm{sh}/\bar n_\mathrm{LSST}$. We add one step
here. A shared galaxy sits at its spectroscopic position in MegaMapper, but at a position
shifted by its photo-$z$ error $\Delta$ in LSST. Its contribution to the cross noise is
therefore multiplied by $\langle e^{i\mathbf{k}\cdot\boldsymbol{\Delta}}\rangle$, which for
Gaussian errors along the line of sight is the photo-$z$ kernel of
equation~\eqref{eq:pz_smear}~\cite{Seo:2003pu}. Together this gives
\begin{equation}
N_{12}(k,\mu) = \frac{f_\mathrm{sh}}{\bar n_\mathrm{LSST}}\,
\exp\!\left[-\tfrac{1}{2}(k\mu\,\sigma_{r})^2\right],
\label{eq:N12}
\end{equation}
Peculiar velocities, by contrast, are the same in both catalogues and do not damp it.
On the $k_\parallel=0$ modes of a thin cell, we replace the kernel by the fraction of the
MegaMapper galaxies of the bin whose photo-$z$ falls in the same bin ($0.38$--$0.45$ for
$2\leq z\leq3$). This is consistent with the leakage treatment above. We test the
dependence on $f_\mathrm{sh}$ in Section~\ref{sec:robustness}. The \HI\ intensity map has no
noise in common with either galaxy sample, so $N_{13} = N_{23} = 0$. In the plane-parallel
approximation, $P_{ab} = P_{ba}$, so these expressions cover all pairs of spectra.

\section{Results}
\label{sec:results}

\subsection{Signal-to-noise ratio in the common volume}

We start with the simplest question: how well can the three surveys detect the power
spectra where they all overlap? Table~\ref{tab:snr} gives the SNR of
equation~\eqref{eq:snr} in the $10{,}000\,\mathrm{deg}^2$ common footprint and the common
redshift range $2 \leq z \leq 3$. Section~\ref{sec:nonoverlap} adds the regions seen by
only one or two of the surveys.

\begin{table}[!ht]
\centering
\caption{%
  Signal-to-noise ratio for the three-tracer combination
  MegaMapper $\otimes$ LSST(photo-$z$) $\otimes$ SKA1-MID Band\,1
  in five bins of width $\Delta z = 0.2$ spanning $z = 2.0$--$3.0$ (labelled by their
  centres), in the $10{,}000\,\mathrm{deg}^2$ footprint common to all three surveys.
  ``Full'' uses all six spectra, ``Auto'' the three auto-spectra, and ``Cross'' the three
cross-spectra. Full and Auto are almost identical. The lower panel gives the $k$-range integrated in each bin,
  $k_{\rm min}^{\rm eff}$, the first point of a grid spaced by $k_f = 2\pi/V_s^{1/3}$
  that lies above $5\times10^{-3}\,h\,\mathrm{Mpc}^{-1}$ (here $2k_f$, since
  $k_f \approx 3.2\times10^{-3}\,h\,\mathrm{Mpc}^{-1}$), and
  $k_{\rm max}(z) = k_{\rm max,0}\,(1+z)^{2/(2+n_{s})}$ with
  $k_{\rm max,0}=0.08\,h\,\mathrm{Mpc}^{-1}$.
}
\label{tab:snr}
\setlength{\tabcolsep}{8pt}
\renewcommand{\arraystretch}{1.25}
\small
\begin{tabular}{c | r r r | r r r}
\hline\hline
  & \multicolumn{3}{c|}{SNR per bin}
  & \multicolumn{3}{c}{Cumulative SNR} \\
\cline{2-7}
$z$ & \multicolumn{1}{c}{Full} & \multicolumn{1}{c}{Auto} & \multicolumn{1}{c|}{Cross}
    & \multicolumn{1}{c}{Full} & \multicolumn{1}{c}{Auto} & \multicolumn{1}{c}{Cross} \\
\hline
$2.1$ & $489$ & $489$ & $193$ & $489$ & $489$ & $193$ \\
$2.3$ & $489$ & $489$ & $191$ & $692$ & $691$ & $271$ \\
$2.5$ & $481$ & $480$ & $187$ & $843$ & $841$ & $329$ \\
$2.7$ & $472$ & $470$ & $181$ & $966$ & $964$ & $376$ \\
$2.9$ & $447$ & $445$ & $170$ & $1{,}064$ & $1{,}062$ & $412$ \\
\hline\hline
\noalign{\vskip 4pt}
\hline\hline
$z$
  & \multicolumn{3}{c|}{$k_{\rm min}^{\rm eff}\;[10^{-3}\,h\,\mathrm{Mpc}^{-1}]$}
  & \multicolumn{3}{c}{$k_{\rm max}\;[h\,\mathrm{Mpc}^{-1}]$} \\
\hline
$2.1$ & \multicolumn{3}{c|}{$6.34$} & \multicolumn{3}{c}{$0.172$} \\
$2.3$ & \multicolumn{3}{c|}{$6.33$} & \multicolumn{3}{c}{$0.179$} \\
$2.5$ & \multicolumn{3}{c|}{$6.33$} & \multicolumn{3}{c}{$0.186$} \\
$2.7$ & \multicolumn{3}{c|}{$6.34$} & \multicolumn{3}{c}{$0.193$} \\
$2.9$ & \multicolumn{3}{c|}{$6.36$} & \multicolumn{3}{c}{$0.200$} \\
\hline\hline
\end{tabular}
\end{table}

The SNR of the full data vector is $\approx450$--$490$ per bin, and $\approx1{,}064$
over $2\leq z\leq3$. Adding the cross-spectra hardly changes it. The ratio of the full to
the auto-only SNR is $1.001$--$1.004$, so the information available only through the
cross-spectra is at most $0.8\%$ of $\mathrm{SNR}^2$ in any bin, and $0.5\%$ in total.

This is not because the cross-spectra are weak. On their own, they give a cumulative
$\mathrm{SNR}\approx412$. Most of this comes from $P_{12}$ (MegaMapper$\times$LSST), which
alone gives $\mathrm{SNR}\approx386$, against $\approx146$ for $P_{13}$ and $\approx8$ for
$P_{23}$. In other words, $P_{12}$ carries $\approx88\%$ of the cross-correlation
$\mathrm{SNR}^2$. Rather, the amplitude information in the cross-spectra is already in the
auto-spectra.

\begin{figure}[!ht]
\centering
\includegraphics[width=\textwidth]{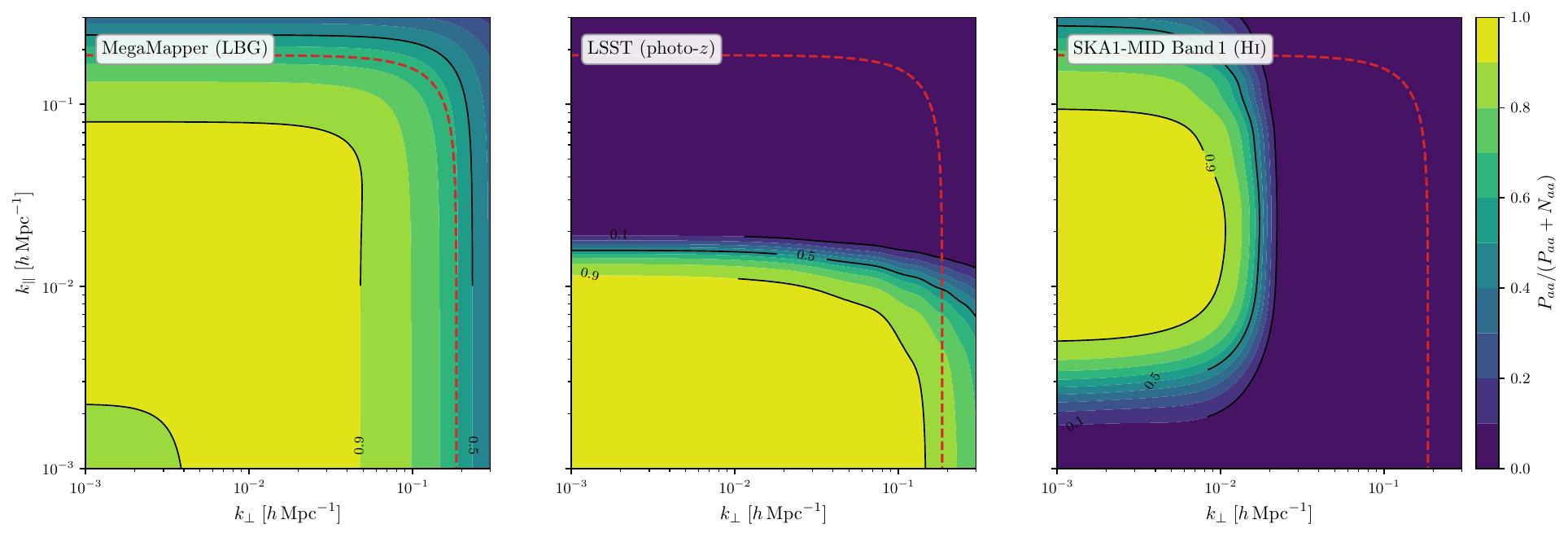}
\caption{Signal fraction $P_{aa}/(P_{aa}+N_{aa})$ of the auto-spectrum of each tracer in
the $(k_\perp, k_\parallel)$ plane at $z = 2.5$, with contours at $0.1$, $0.5$ and $0.9$.
A value of unity means that a mode is measured at the sample-variance limit. The red
dashed line marks $k_\mathrm{max}(z)$. \textit{Left:} MegaMapper; \textit{centre:} LSST,
limited to $k_\parallel \lesssim \sigma_r^{-1}$ by photo-$z$ damping; \textit{right:}
SKA1-MID Band\,1, limited to small $k_\perp$ by the primary beam and to
$k_\parallel \gtrsim k_\mathrm{fg}$ by the foreground filter. The three tracers cover very
different parts of the plane.}
\label{fig:kspace}
\end{figure}

The reason is that the three tracers see different sets of Fourier modes
(Figure~\ref{fig:kspace}). MegaMapper is signal-dominated, with $\bar n P \approx 4$ for
transverse modes at $k = 0.1\,h\,\mathrm{Mpc}^{-1}$ and $z = 2.5$ (and more along the line of
sight). It therefore measures most modes close to the sample-variance limit. LSST's
photo-$z$ scatter, $\sigma_r \approx 139\,h^{-1}\mathrm{Mpc}$ at $z=2.5$, leaves only
near-transverse modes, $|\mu| \lesssim (k\sigma_r)^{-1} \approx 0.07$ at
$k = 0.1\,h\,\mathrm{Mpc}^{-1}$. In our thin redshift cells, only the $k_\parallel = 0$ plane
survives, and leakage between bins dilutes it. LSST is strongly signal-dominated on
these modes ($\bar n P \approx 15$), but they are a small fraction of the total. Also,
MegaMapper and LSST share galaxies, so their shot noise is correlated
(equation~\ref{eq:N12}). The SKA1-MID beam has a comoving width (FWHM) of
$\approx 240\,h^{-1}\mathrm{Mpc}$ at $z=2.5$ ($\sigma_\mathrm{beam}\approx100\,h^{-1}\mathrm{Mpc}$). It
suppresses the \HI\ auto-spectrum tenfold at $k_\perp \approx 0.015\,h\,\mathrm{Mpc}^{-1}$. On the near-radial modes that remain, the
\HI\ signal exceeds the thermal noise: the signal fraction
$P_{33}/(P_{33}+N_{33})$ is $\approx 0.9$ at $k_\parallel = 0.1\,h\,\mathrm{Mpc}^{-1}$ and
$\approx 1.0$ on the largest radial scales. Sample-variance cancellation needs two tracers
that both measure the same modes with a high signal-to-noise ratio. Here, each extra
tracer measures only a small subset of the modes that MegaMapper already measures.

The SNR per bin falls only slowly across $2 \leq z \leq 3$. This is because the growing
comoving volume and $k_\mathrm{max}$ largely make up for the rising shot noise of both
galaxy samples.

\subsection{Including all information: non-overlapping sky and redshift}
\label{sec:nonoverlap}

\begin{figure}[!ht]
\centering
\includegraphics[width=\textwidth]{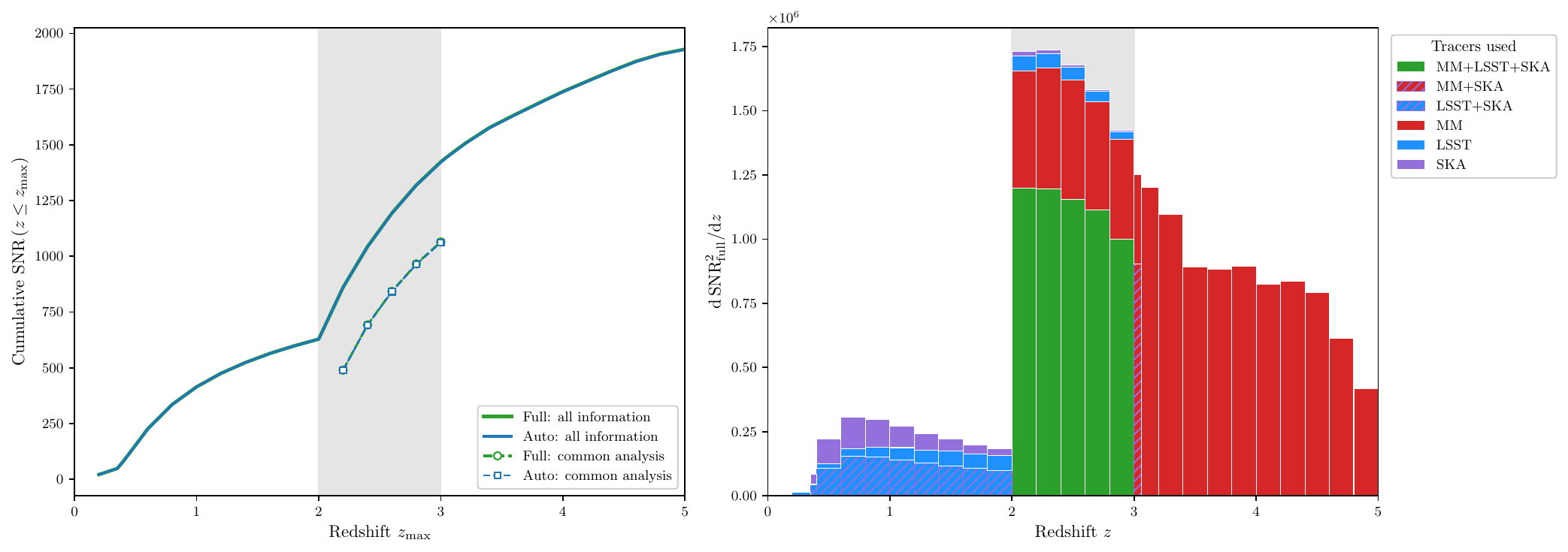}
\caption{Information from the full observed volume. \textit{Left:} cumulative SNR up
to $z_\mathrm{max}$ for the full data vector (green) and the auto-spectra only (blue),
using all cells of the sky $\times$ redshift decomposition (solid) and the common
three-tracer analysis of Table~\ref{tab:snr} (dashed, open markers). \textit{Right:}
$\mathrm{SNR}^2_\mathrm{full}$ per unit redshift, stacked by the tracers used in each
cell: all three (green), pairs (hatched in the colours of the two tracers), and the
single tracers MegaMapper (red), LSST (blue) and SKA1-MID Band\,1 (purple). The grey
band marks the common range $2 \leq z \leq 3$.}
\label{fig:regions}
\end{figure}

So far we have used only the volume that all three surveys observe. We now extend the
forecast to the full observed volume, $0 \leq z \leq 5$ over the union of the footprints,
using the cells of equations~\eqref{eq:region_area}--\eqref{eq:snr_regions}.
Table~\ref{tab:regions} and Figure~\ref{fig:regions} show the result.

\begin{table}[!ht]
\centering
\caption{%
  Cumulative full-data-vector SNR for each group of cells in the sky $\times$ redshift
  decomposition, and the fraction of the total $\mathrm{SNR}^2$ it contributes.
  Footprints: MegaMapper $14{,}000\,\mathrm{deg}^2$ ($2<z<5$), LSST
  $18{,}000\,\mathrm{deg}^2$ ($0<z<3$), SKA1-MID Band\,1 $20{,}000\,\mathrm{deg}^2$
  ($0.35<z<3.06$), with a $10{,}000\,\mathrm{deg}^2$ triple overlap and no area shared
  by exactly two surveys. ``Sky region'' gives the surveys whose footprint covers the
  area; ``Tracers used'' those also present in redshift (equation~\ref{eq:Seff}). With a
  single tracer the full and auto-only data vectors coincide. The total is the quadrature
  sum of all cells (equation~\ref{eq:snr_regions}).%
}
\label{tab:regions}
\setlength{\tabcolsep}{6pt}
\renewcommand{\arraystretch}{1.25}
\small
\begin{tabular}{l l c r r r}
\hline\hline
Tracers used & Sky region & $z$ range & Area [$\mathrm{deg}^2$] & SNR & Share of $\mathrm{SNR}^2$ \\
\hline
MM + LSST + SKA & All three  & $2$--$3$ & $10{,}000$ & $1{,}064$ & $30.5\%$ \\
\hline
LSST + SKA      & All three  & $0.35$--$2$ & $10{,}000$ & $450$ & $5.4\%$ \\
MM + SKA        & All three  & $3$--$3.06$ & $10{,}000$ & $233$ & $1.5\%$ \\
\hline
MM              & MM only    & $2$--$5$ & $4{,}000$ & $961$ & $24.8\%$ \\
MM              & All three  & $3.06$--$5$ & $10{,}000$ & $1{,}075$ & $31.1\%$ \\
LSST            & LSST only  & $0$--$3$ & $8{,}000$ & $345$ & $3.2\%$ \\
LSST            & All three  & $0$--$0.35$ & $10{,}000$ & $36$ & $<0.1\%$ \\
SKA             & SKA only   & $0.35$--$3.06$ & $10{,}000$ & $361$ & $3.5\%$ \\
\hline
\multicolumn{3}{l}{\textbf{Total} ($0 \leq z \leq 5$)} & $\mathbf{32{,}000}$ & $\mathbf{1{,}929}$ & $100\%$ \\
\hline\hline
\end{tabular}
\end{table}

Using all of the observed volume raises the SNR from $\approx1{,}064$ in the common
analysis to $\approx1{,}929$, a factor of $\approx1.81$. The cells with all three tracers
provide only $\approx30\%$ of the total $\mathrm{SNR}^2$. The other $\approx70\%$ comes from
regions where only one or two surveys are present. If we keep $2 \leq z \leq 3$ but add
the sky outside the common footprint, the SNR is $\approx1{,}277$ (a factor of
$\approx1.20$). The rest of the gain therefore comes from outside the common redshift
range.

Most of this extra information comes from MegaMapper alone, which contributes
$\approx56\%$ of the total $\mathrm{SNR}^2$. Of this, $\approx25\%$ comes from the
$4{,}000\,\mathrm{deg}^2$ that only MegaMapper observes ($2<z<5$), and $\approx31\%$ from
the common footprint above $z=3.06$, where it is the only tracer. At $0.35\leq z<2$, LSST
and SKA1-MID overlap in the common footprint and contribute $\mathrm{SNR}\approx450$
($\approx5.4\%$). Again, the auto-spectra carry almost all of it: the full data vector
exceeds the auto-only one by only $\approx0.1\%$ in $\mathrm{SNR}^2$. The LSST$\times$SKA
cross-spectrum alone gives $\mathrm{SNR}\approx103$, about three quarters of it from
$z \leq 1$, where the comoving beam is smallest. LSST alone contributes $\approx3.2\%$,
SKA1-MID alone $\approx3.5\%$, and the thin $3.0 \leq z \leq 3.06$ shell, where MegaMapper
and SKA1-MID overlap without LSST, $\approx1.5\%$. The LSST and SKA1-MID shares are
small for the same reason as before: LSST keeps only near-transverse modes and SKA1-MID
only near-radial ones.

\subsection{Growth-rate constraints}
\label{sec:fsigma8}

\begin{figure}[!ht]
\centering
\includegraphics[width=\textwidth]{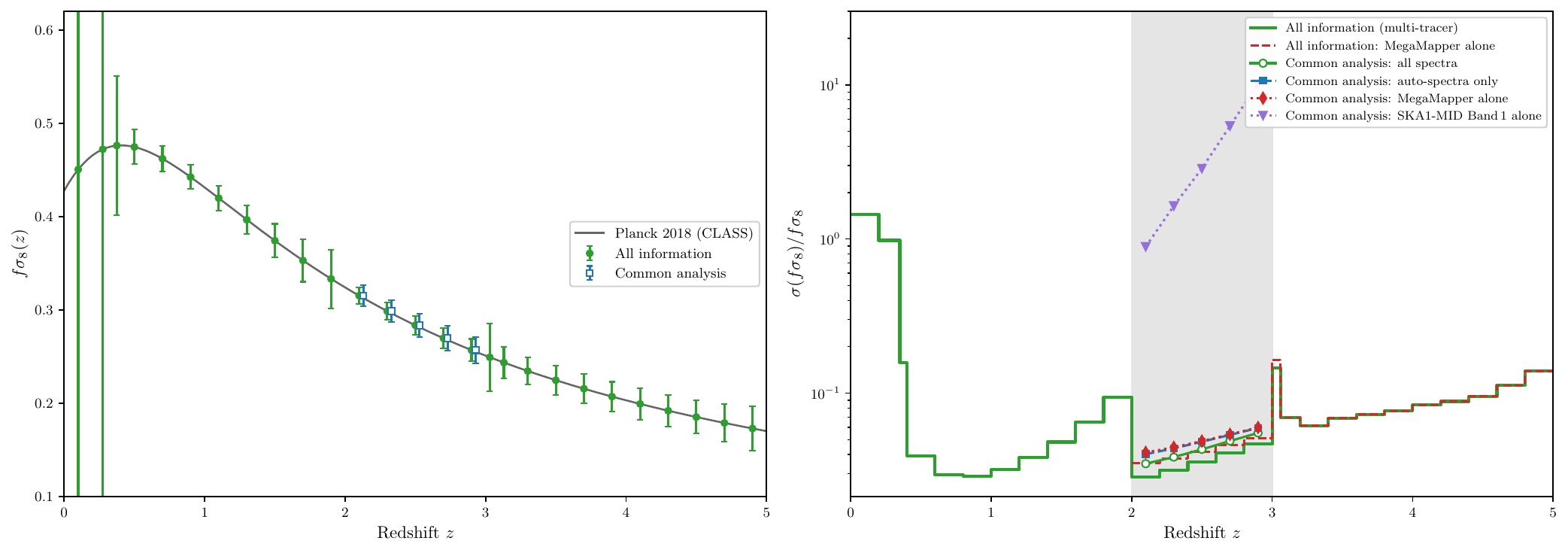}
\caption{Forecast growth-rate constraints, marginalised over all the parameters of
equation~\eqref{eq:params}. \textit{Left:} fiducial $f\sigma_8(z)$ from CLASS
with the $1\sigma$ errors from all information (green) and from the common three-tracer
analysis (blue squares). \textit{Right:} fractional error per redshift bin for all
information (green line), for MegaMapper alone over its full volume (red dashed) and, in
the common volume (grey band), for all six spectra, the auto-spectra only, MegaMapper
alone and SKA1-MID Band\,1 alone. Outside the common volume, MegaMapper alone sets the
errors at $z>3$, and SKA1-MID with LSST sets them at $z<2$.}
\label{fig:fsigma8}
\end{figure}

The SNR tells us how well the power spectra are detected, but not how well they
constrain cosmology. We now forecast constraints on the growth rate, $f\sigma_8(z)$. We
keep the shape of the power spectrum fixed, but include the Alcock--Paczynski (AP)
distortion~\cite{Alcock:1979mp, Ballinger:1996cd}, which arises when the assumed cosmology
differs from the true one. With dilation parameters $\alpha_\parallel$ and $\alpha_\perp$
along and across the line of sight, the observed spectra are~\cite{Ballinger:1996cd,
Sailer:2021yzm}
\begin{equation}
\begin{split}
P^\mathrm{obs}_{ab}(z,k,\mu) ={}& \frac{D_a D_b}{\alpha_\parallel\alpha_\perp^2}\,
\bigl[T_a + c_a(\mu')\tfrac{k'^2}{k_*^2}\bigr]\bigl[T_b + c_b(\mu')\tfrac{k'^2}{k_*^2}\bigr]
\frac{P_m(z,k')}{\sigma_8^2(z)}\\
&+ \delta_{ab}\bigl[N_{aa} + N_{2,a}(\mu k)^2 + N_{4,a}(\mu k)^4\bigr] + (1-\delta_{ab})N_{ab},
\end{split}
\label{eq:Pfs8}
\end{equation}
where $T_a = b_a\sigma_8 + f\sigma_8\,\mu'^2$,
$k' = k\,[\mu^2/\alpha_\parallel^2 + (1-\mu^2)/\alpha_\perp^2]^{1/2}$ and
$\mu' = \mu\,k/(\alpha_\parallel k')$. The transfer functions $D_a$ act in observed
coordinates. Linear theory alone is not accurate enough at our $k_\mathrm{max}$, so we
follow the extended linear model of Sailer et al.~\cite{Sailer:2021yzm}. Each tracer gets
counterterms $c_a(\mu) = c_{a,0} + c_{a,2}\mu^2 + c_{a,4}\mu^4$, with
$k_* = 1\,h\,\mathrm{Mpc}^{-1}$, which absorb the leading small-scale and Fingers-of-God
corrections. Each tracer also gets scale-dependent stochastic terms, $N_{2,a}$ and
$N_{4,a}$. All of these vanish in the fiducial model. The stochastic terms enter only the
auto-spectra, because they describe the small-scale randomness of each tracer, which is
uncorrelated between LBGs and the \HI\ field. For the galaxies that MegaMapper and LSST
share, the cross shot noise of equation~\eqref{eq:N12} applies. We test both of these
assumptions below. In each redshift bin the free parameters, which extend the parameter
set of ref.~\cite{Sailer:2021yzm} to three tracers, are
\begin{equation}
\boldsymbol\theta = \bigl(f\sigma_8,\;b_a\sigma_8,\;
\alpha_\parallel,\;\alpha_\perp,\;N_{aa},\;c_{a,0},\;c_{a,2},\;c_{a,4},\;N_{2,a},\;N_{4,a}\bigr),
\qquad a = 1,2,3,
\label{eq:params}
\end{equation}
i.e.\ the growth rate, the linear bias of every tracer times $\sigma_8(z)$, the AP
dilations, the amplitudes of the shot and thermal noise, and the nuisance terms. This is
$24$ parameters in total. Some directions cannot be constrained by a given tracer, for
example the $\mu^4$ counterterm of LSST, which sees only near-transverse modes. We
regularise these with broad Gaussian priors: $\sigma(c_{a,n}) = 10$,
$\sigma(N_{2,a}) = 10\,N_{aa}L^2$ and $\sigma(N_{4,a}) = 10\,N_{aa}L^4$, with
$L = 5\,h^{-1}\mathrm{Mpc}$. Making these priors ten times broader raises the $f\sigma_8$
errors by less than $1\%$ in the common volume, and by at most $6\%$ in any bin with
$z\geq2$. In the LSST and SKA1-MID bins at $0.35<z<2$, the growth-rate information comes
from the near-radial \HI\ modes. There the errors are partly set by these priors, and grow
by up to $36\%$.
Generalising equation~\eqref{eq:fisher_general}, and adding independent cells as in
equation~\eqref{eq:snr_regions}~\cite{Viljoen:2020efi, Dlamini:2023afk}, the Fisher matrix
of each bin is the sum over its cells and $(k,\mu)$ modes,
\begin{equation}
F_{\alpha\beta} = \sum_\mathrm{cells}\sum_{k,\mu} N_\mathrm{modes}\,
\partial_\alpha \tilde{\mathbf{P}}^{\rm T}\,\mathbf{C}^{-1}\,\partial_\beta \tilde{\mathbf{P}},
\label{eq:fisher_fs8}
\end{equation}
where $N_\mathrm{modes}$ is given by equation~\eqref{eq:Nmodes}, $\tilde{\mathbf{P}}$
contains the spectra of the tracers used in the cell, and $\mathbf{C}$ is the per-mode
Gaussian covariance of equation~\eqref{eq:cov_general}. We compute the derivatives with
respect to $\alpha_\parallel$ and $\alpha_\perp$ numerically, and the others analytically.
Table~\ref{tab:fsigma8} and Figure~\ref{fig:fsigma8} give the errors that follow from
equations~\eqref{eq:Pfs8}--\eqref{eq:fisher_fs8}.

\begin{table}[!ht]
\centering
\caption{%
  Forecast marginalised fractional error $\sigma(f\sigma_8)/f\sigma_8$ [\%] in the five
  bins of the common analysis, marginalised over all the parameters of
  equation~\eqref{eq:params}: $b_a\sigma_8$ for every tracer used, the
  Alcock--Paczynski parameters, the noise amplitudes, and the counterterms and stochastic
  terms of every tracer. Columns 3--6 use the $10{,}000\,\mathrm{deg}^2$ triple-overlap
  volume only: all six spectra, the three auto-spectra, MegaMapper alone and SKA1-MID
  Band\,1 alone (LSST alone does not constrain $f\sigma_8$). Columns 7--8 use every cell of
  the bin (common volume plus the MegaMapper-only and LSST-only sky), with all tracers and
  with MegaMapper alone over its full $14{,}000\,\mathrm{deg}^2$. The last column repeats
  column 3 without the counterterms and stochastic terms. The last row gives the error on
  a common amplitude $A$ of $f\sigma_8(z)$ over all bins of each case ($0 \leq z \leq 5$
  for ``all information'', $2\leq z\leq5$ for MegaMapper alone).%
}
\label{tab:fsigma8}
\setlength{\tabcolsep}{4.5pt}
\renewcommand{\arraystretch}{1.25}
\small
\begin{tabular}{c c | c c c c | c c | c}
\hline\hline
 & & \multicolumn{4}{c|}{Common volume} & \multicolumn{2}{c|}{All information} & No counter- \\
$z$ & $f\sigma_8$ & All spectra & Autos & MM alone & SKA alone & All tracers & MM alone & terms \\
\hline
$2.1$ & $0.315$ & $3.48$ & $4.02$ & $4.13$ & $89$ & $2.86$ & $3.52$ & $2.72$ \\
$2.3$ & $0.299$ & $3.85$ & $4.38$ & $4.45$ & $164$ & $3.17$ & $3.78$ & $2.97$ \\
$2.5$ & $0.284$ & $4.32$ & $4.84$ & $4.89$ & $286$ & $3.59$ & $4.14$ & $3.26$ \\
$2.7$ & $0.270$ & $4.89$ & $5.36$ & $5.40$ & $541$ & $4.09$ & $4.59$ & $3.61$ \\
$2.9$ & $0.257$ & $5.52$ & $5.95$ & $5.98$ & $1019$ & $4.66$ & $5.09$ & $4.17$ \\
\hline
\multicolumn{2}{l|}{$\sigma(A)/A$} & $1.90$ & $2.13$ & $2.16$ & $74.6$ & $0.95$ & $1.48$ & $1.45$ \\
\hline\hline
\end{tabular}
\end{table}

In the common volume, all six spectra measure $f\sigma_8$ to $3.5$--$5.5\%$ per
$\Delta z = 0.2$ bin, and a common amplitude of $f\sigma_8(z)$ to $1.90\%$. It is useful
to see where this error comes from. With only the biases free, the errors would be
$1.2$--$1.7\%$ per bin. Marginalising over the AP parameters and the noise amplitudes
inflates them by a factor of $2.3$--$2.5$ (to $2.7$--$4.2\%$). This is mainly because
$f\sigma_8$ and $\alpha_\parallel$ both change the anisotropy along the line of sight.
The counterterms and stochastic terms add a further factor of $1.3$--$1.4$, because their
$\mu^2$ and $\mu^4$ terms are partly degenerate with redshift-space distortions.

\subsubsection*{Where does the multi-tracer gain come from?}

Unlike the SNR, the growth-rate constraint does benefit from combining the tracers, once
these nuisance terms are free. All six spectra improve on MegaMapper alone by $8$--$16\%$
per bin, and the amplitude error falls from $2.16\%$ to $1.90\%$, a $12\%$ improvement.
Three tests show that this is a cross-correlation effect acting on the nuisance
parameters. The gain disappears when only the biases are free (at most $0.4\%$). It also
disappears when the counterterms and stochastic terms are left out (at most $0.8\%$). And
the auto-spectra alone give at most $2.6\%$ per bin ($\sigma(A)/A=2.13\%$).

Table~\ref{tab:gain} identifies its origin. MegaMapper and SKA1-MID together ($P_{11}$,
$P_{13}$, $P_{33}$) already give $6$--$15\%$. MegaMapper and LSST together give at most
$1\%$, and removing $P_{13}$ from the full data vector leaves at most $2.7\%$. The gain
is therefore a MegaMapper$\times$\HI\ effect. The physical reason is as follows. In the
MegaMapper auto-spectrum, the $\mu$-dependent counterterms $c_{1,n}$ and the stochastic
terms $N_{2,1}(\mu k)^2$ and $N_{4,1}(\mu k)^4$ are partly degenerate with the
redshift-space term $f\sigma_8\,\mu^2$. The degeneracy is strongest on near-radial modes,
which are exactly the modes that SKA1-MID measures. The cross-spectrum $P_{13}$ contains
the same MegaMapper field, but in a different combination. In $P_{11}$ the response to
$f\sigma_8$ is $\propto 2T_1\mu^2$ and the response to $c_{1,n}$ is
$\propto 2T_1\mu^n k^2/k_*^2$. In $P_{13}$ they are $\propto (T_1+T_3)\mu^2$ and
$\propto T_3\mu^n k^2/k_*^2$. The ratio of the two responses therefore differs between the
spectra by the factor $(T_1+T_3)/T_3$, and $P_{33}$ fixes the \HI\ amplitude $T_3$. The
pair $P_{13}$, $P_{33}$ therefore separates the MegaMapper redshift-space distortions from
its counterterms on the near-radial modes. $P_{13}$ also contains none of the MegaMapper
auto-stochastic terms, which helps further. In other words, the intensity map gives
MegaMapper a second, differently weighted view of the modes where its own nuisance model
is most uncertain.

Further tests support this picture. Fixing the MegaMapper counterterms in both analyses
reduces the gain to $2$--$5\%$, and fixing its stochastic terms reduces it to
$3$--$7\%$, so both sets of nuisance terms take part. The gain does not need the absence
of cross-stochasticity. Adding free cross-stochastic terms
$N_{ab}+N_{2,ab}(\mu k)^2+N_{4,ab}(\mu k)^4$ to $P_{13}$ leaves $8$--$15\%$, and adding
them to $P_{12}$ leaves $6$--$15\%$. The different weighting of the counterterms, rather
than the missing stochastic terms in $P_{13}$, is therefore the main effect.

\begin{table}[!ht]
\centering
\caption{%
  Origin of the multi-tracer improvement in the common volume: fractional reduction
  $1-\sigma(f\sigma_8)/\sigma_\mathrm{MM}(f\sigma_8)$ [\%] of the fully marginalised error
  relative to MegaMapper alone. Columns 2--5 vary the data vector: all six spectra,
  MegaMapper with SKA1-MID ($P_{11}$, $P_{13}$, $P_{33}$), MegaMapper with LSST ($P_{11}$,
  $P_{12}$, $P_{22}$), and all spectra except $P_{13}$. Columns 6--7 use all six spectra
  but fix the MegaMapper stochastic terms $N_{2,1}$ and $N_{4,1}$, or the MegaMapper
  counterterms $c_{1,n}$, in both analyses. Columns 8--9 add free cross-stochastic terms
  $N_{ab}+N_{2,ab}(\mu k)^2+N_{4,ab}(\mu k)^4$, with fiducial values zero and Gaussian
  priors $\sigma(N_{ab}) = 10N_1$, $\sigma(N_{2,ab}) = 10N_1L^2$ and
  $\sigma(N_{4,ab}) = 10N_1L^4$, where $N_1$ is the MegaMapper shot noise and
  $L = 5\,h^{-1}\mathrm{Mpc}$ (the widths used for the auto-stochastic terms), to
  $P_{12}$, multiplied by the photo-$z$ kernel as in equation~\eqref{eq:N12}, or to $P_{13}$.
The gain needs $P_{13}$ and the free MegaMapper nuisance terms, and survives free
cross-stochastic terms.%
}
\label{tab:gain}
\setlength{\tabcolsep}{4pt}
\renewcommand{\arraystretch}{1.2}
\small
\begin{tabular}{c | c c c c | c c | c c}
\hline\hline
 & \multicolumn{4}{c|}{Data vector} & \multicolumn{2}{c|}{MM terms fixed} & \multicolumn{2}{c}{Free cross-stochastic} \\
$z$ & All & MM+SKA & MM+LSST & No $P_{13}$ & $N_{2,1},N_{4,1}$ & $c_{1,n}$ & $P_{12}$ & $P_{13}$ \\
\hline
$2.1$ & $15.6$ & $14.6$ & $0.2$ & $2.7$ & $7.0$ & $5.2$ & $14.8$ & $15.1$ \\
$2.3$ & $13.5$ & $11.4$ & $0.2$ & $1.6$ & $6.2$ & $4.2$ & $11.6$ & $13.3$ \\
$2.5$ & $11.6$ & $8.6$ & $0.3$ & $1.1$ & $5.0$ & $3.9$ & $8.9$ & $11.5$ \\
$2.7$ & $9.4$ & $6.6$ & $0.5$ & $1.0$ & $3.6$ & $3.5$ & $7.0$ & $9.3$ \\
$2.9$ & $7.7$ & $5.9$ & $1.0$ & $1.4$ & $3.4$ & $2.1$ & $6.4$ & $7.6$ \\
\hline\hline
\end{tabular}
\end{table}

On their own, the other two tracers constrain the growth rate poorly in the common
volume. SKA1-MID alone measures $f\sigma_8$ only to $89$--$1019\%$ per bin. At $z>2$, its
beam leaves too few modes to separate the growth rate from the bias and the nuisance
terms. LSST alone does not constrain it at all ($\sigma(A)/A \approx 320\%$), because the
photo-$z$ damping removes the line-of-sight modes that carry the redshift-space
distortion signal.

\subsubsection*{All information}

Using all of the observed volume tightens the amplitude constraint to
$\sigma(A)/A = 0.95\%$ over $0 \leq z \leq 5$ ($0.67\%$ without counterterms and
stochastic terms, and $0.33\%$ with only the biases free). Per-bin errors fall below $3\%$
in 3 of the 27 redshift bins (Figure~\ref{fig:fsigma8}). However, this number should not
be read as a multi-tracer result. MegaMapper alone, over its full
$14{,}000\,\mathrm{deg}^2$ and $2<z<5$, gives $\sigma(A)/A = 1.48\%$ (Table~\ref{tab:fsigma8}).
And dropping all cross-spectra from the all-information analysis only changes $0.95\%$ to
$0.99\%$.

Split by redshift, the all-information constraint comes from three nearly independent
pieces of similar weight:
\begin{enumerate}[label=(\roman*)]
    \item \textbf{$z<2$, LSST and SKA1-MID ($\sigma(A)/A = 1.35\%$).} Here the comoving beam is
    small enough for the intensity map to measure redshift-space distortions, and LSST
    calibrates the bias. These errors are partly set by the nuisance priors. Ten times
    broader priors raise this piece to $1.63\%$, and the all-information result to
    $1.03\%$.
    \item \textbf{$2\leq z\leq3$ ($1.57\%$),} against $1.84\%$ for MegaMapper alone over the
    same range.
    \item \textbf{$z>3$, MegaMapper alone ($2.50\%$).}
\end{enumerate}
The gain from adding the other surveys is therefore mostly a gain in volume, not in
multi-tracer information. To avoid leaning on the prior-limited $z<2$ cells, we can
restrict the analysis to $2\leq z\leq5$. All tracers then give $\sigma(A)/A = 1.33\%$
($1.34\%$ with ten times broader priors), against $1.48\%$ for MegaMapper alone and
$1.44\%$ without cross-spectra. This $10\%$ improvement comes from the common volume.
Within $2 \leq z \leq 3$, adding the MegaMapper-only sky improves the per-bin errors by
$16$--$18\%$ relative to the common analysis.

\begin{figure}[!ht]
\centering
\includegraphics[width=0.9\textwidth]{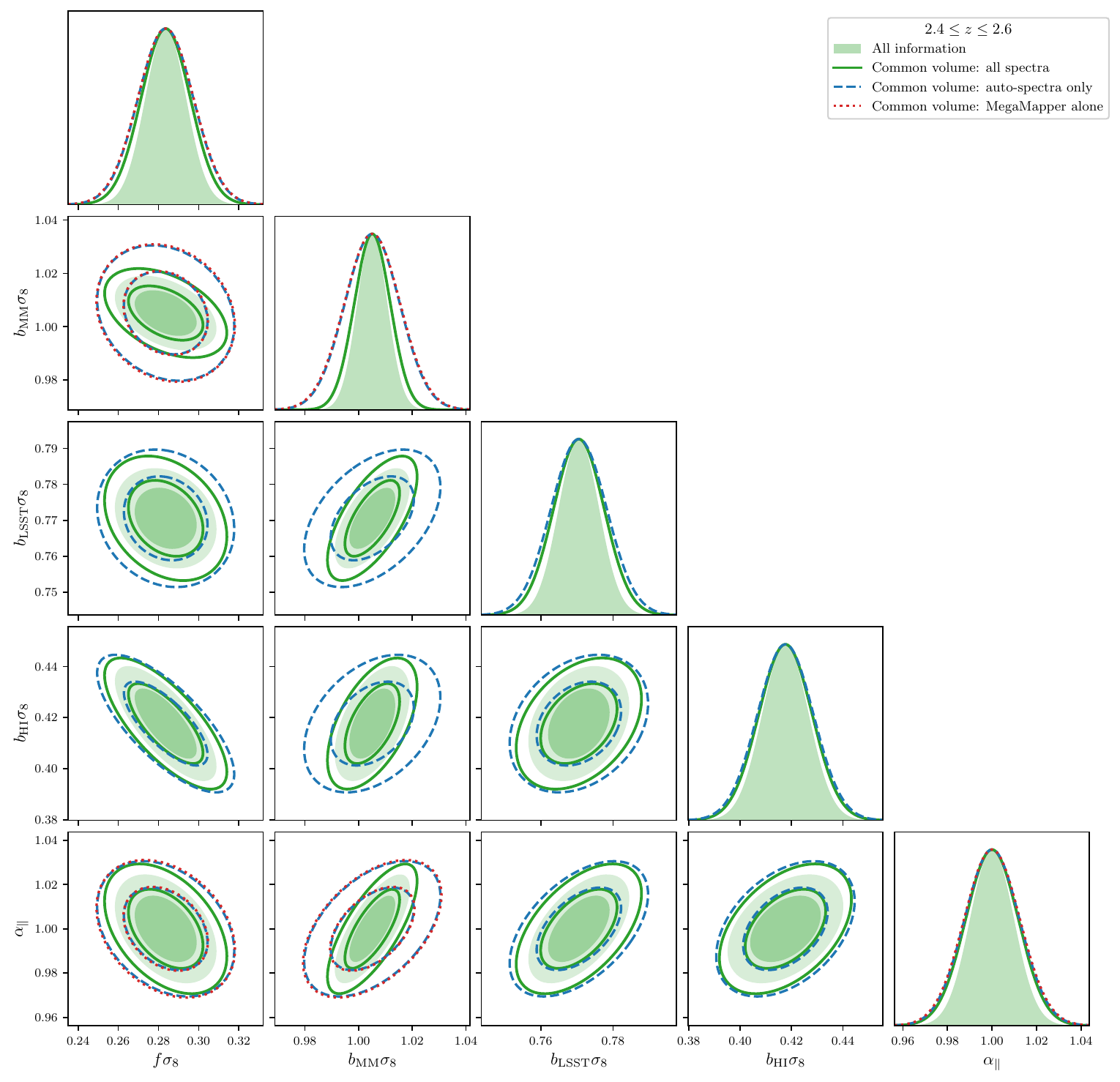}
\caption{Marginalised Fisher constraints on $f\sigma_8$, the bias amplitudes
$b_a\sigma_8$ and $\alpha_\parallel$ in the $2.4 \leq z \leq 2.6$ redshift bin, marginalised over
$\alpha_\perp$, the noise amplitudes and the nuisance terms. Off-diagonal panels show the
$68\%$ and $95\%$ contours, and diagonal panels the one-dimensional marginalised
distributions. Filled green: all information in the bin; solid green: all six spectra in
the common volume; dashed blue: auto-spectra only in the common volume; dotted red:
MegaMapper alone in the common volume (no constraint on $b_\mathrm{LSST}\sigma_8$ or
$b_\mathrm{HI}\sigma_8$). Adding the other tracers shrinks the bias contours more than the
$f\sigma_8$ contour.}
\label{fig:contours}
\end{figure}

Figure~\ref{fig:contours} shows the $68\%$ and $95\%$ Fisher contours of $f\sigma_8$, the
three bias amplitudes and $\alpha_\parallel$ in the $2.4 \leq z \leq 2.6$ bin. All six
spectra give $\sigma(f\sigma_8) = 12.2\times10^{-3}$, against $13.9\times10^{-3}$ for
MegaMapper alone and $13.7\times10^{-3}$ for the auto-spectra. This is a $12\%$
improvement, and $\sigma(\alpha_\parallel)$ improves from $1.25\%$ to $1.18\%$. The extra
tracers tighten the bias amplitudes more strongly. $\sigma(b_\mathrm{MM}\sigma_8)$ falls
from $0.0104$ (MegaMapper alone) to $0.0067$ (all spectra), a $35\%$ reduction, and
$\sigma(b_\mathrm{HI}\sigma_8)$ from $0.0108$ (auto-spectra) to $0.0103$. This is because
the cross-spectra calibrate the relative amplitudes of the tracers on the modes they
share. The $f\sigma_8$--$\alpha_\parallel$ correlation coefficient is $-0.42$ for all
spectra and $-0.30$ for MegaMapper alone. Adding all information in the bin (filled
contours) shrinks every contour further, to $\sigma(f\sigma_8) = 10.2\times10^{-3}$, through
the extra volume.

\subsection{Robustness to modelling assumptions}
\label{sec:robustness}

Our forecast rests on several modelling choices. In this section we change them one at a time and see how the main results respond. Table~\ref{tab:robust} lists the variants. They cover the shared-galaxy fraction, the SKA1-MID area and number of dishes, the footprint overlaps, the Fingers-of-God dispersion $\sigma_v$, the redshift bin width and the photo-$z$ leakage treatment, the MegaMapper number density, the width of the nuisance priors, the foreground scale and the non-linear cut-off.

\begin{table}[!ht]
\centering
\caption{%
  Robustness of the main results to the modelling assumptions. For the common
  three-tracer volume: cumulative SNR, fraction of $\mathrm{SNR}^2$ available only through
  the cross-spectra, the error on a common amplitude of $f\sigma_8(z)$ for all spectra and
  for MegaMapper alone, and the improvement of the former over the latter. For all
  information: cumulative SNR and $\sigma(A)/A$ for all tracers and for MegaMapper alone.
  All growth-rate errors are marginalised over all the parameters of
  equation~\eqref{eq:params}. Each row changes one assumption with respect to the
  fiducial case.
  $^{a}$\,Areas shared by exactly two surveys added: $A_{12}=12{,}000$, $A_{13}=11{,}000$
  and $A_{23}=13{,}000\,\mathrm{deg}^2$ (pairwise overlaps including the triple overlap).
  $^{b}$\,Independent bins without the leakage correction of
  equations~\eqref{eq:wij}--\eqref{eq:Nleak}.
  $^{c}$\,The MeerKAT dishes of AA$^*$ observe only above $580\,\mathrm{MHz}$
  ($z\lesssim1.45$), so this row is optimistic at $2\leq z\leq3$, where the
  $N_d=80$ row applies.%
}
\label{tab:robust}
\setlength{\tabcolsep}{3pt}
\renewcommand{\arraystretch}{1.15}
\small
\begin{tabular}{l | r r r r r | r r r}
\hline\hline
 & \multicolumn{5}{c|}{Common volume} & \multicolumn{3}{c}{All information} \\
 & & Cross & $\sigma(A)/A$ & MM alone & Gain & & $\sigma(A)/A$ & MM alone \\
Variant & SNR & [\%] & [\%] & [\%] & [\%] & SNR & [\%] & [\%] \\
\hline
Fiducial & $1{,}064$ & $0.46$ & $1.90$ & $2.16$ & $12$ & $1{,}929$ & $0.95$ & $1.48$ \\ \hline
$f_\mathrm{sh} = 0$ (disjoint samples) & $1{,}067$ & $0.73$ & $1.89$ & $2.16$ & $13$ & $1{,}930$ & $0.95$ & $1.48$ \\
$f_\mathrm{sh} = 0.5$ & $1{,}066$ & $0.58$ & $1.89$ & $2.16$ & $12$ & $1{,}930$ & $0.95$ & $1.48$ \\
SKA area $10{,}000\,\mathrm{deg}^2$ & $1{,}065$ & $0.46$ & $1.85$ & $2.16$ & $14$ & $1{,}900$ & $0.99$ & $1.48$ \\
Pairwise overlaps$^{\,a}$ & $1{,}064$ & $0.46$ & $1.90$ & $2.16$ & $12$ & $1{,}927$ & $0.94$ & $1.48$ \\
No FoG ($\sigma_v = 0$) & $1{,}079$ & $0.44$ & $1.87$ & $2.14$ & $13$ & $1{,}966$ & $0.94$ & $1.46$ \\
$\sigma_v = 500\,\mathrm{km\,s^{-1}}$ & $1{,}038$ & $0.48$ & $1.96$ & $2.20$ & $11$ & $1{,}867$ & $0.97$ & $1.52$ \\
$\Delta z = 0.1$ bins & $1{,}060$ & $0.53$ & $1.88$ & $2.23$ & $16$ & $1{,}890$ & $1.15$ & $1.63$ \\
$\Delta z = 0.4$ bins & $1{,}066$ & $0.34$ & $1.91$ & $2.21$ & $13$ & $1{,}960$ & $0.86$ & $1.50$ \\
$\Delta z = 1.0$ bins & $1{,}090$ & $0.20$ & $1.93$ & $2.28$ & $15$ & $1{,}996$ & $0.85$ & $1.55$ \\
No photo-$z$ leakage$^{\,b}$ & $1{,}102$ & $0.04$ & $1.86$ & $2.16$ & $14$ & $2{,}024$ & $0.91$ & $1.48$ \\
MM $n_\mathrm{LBG}(z>3)$ unrescaled & $1{,}064$ & $0.46$ & $1.90$ & $2.16$ & $12$ & $1{,}873$ & $0.95$ & $1.51$ \\
MM $\epsilon_\mathrm{eff}=1$ (all LBGs) & $1{,}258$ & $0.05$ & $1.71$ & $1.97$ & $13$ & $2{,}324$ & $0.89$ & $1.31$ \\
$N_d = 144$ (AA$^*$)$^{\,c}$ &$1{,}064$ & $0.45$ & $1.92$ & $2.16$ & $11$ & $1{,}923$ & $0.97$ & $1.48$ \\
$N_d = 80$ & $1{,}064$ & $0.45$ & $1.98$ & $2.16$ & $8$ & $1{,}913$ & $1.02$ & $1.48$ \\
Nuisance priors $\times10$ & $1{,}064$ & $0.46$ & $1.90$ & $2.20$ & $13$ & $1{,}929$ & $1.03$ & $1.50$ \\
$k_\mathrm{fg} = 0.01\,h\,\mathrm{Mpc}^{-1}$ & $1{,}064$ & $0.46$ & $1.90$ & $2.16$ & $12$ & $1{,}928$ & $0.96$ & $1.48$ \\
$k_\mathrm{fg} = 0.02\,h\,\mathrm{Mpc}^{-1}$ & $1{,}064$ & $0.46$ & $1.90$ & $2.16$ & $12$ & $1{,}925$ & $1.03$ & $1.48$ \\
$k_{\max,0} = 0.06\,h\,\mathrm{Mpc}^{-1}$ & $763$ & $0.36$ & $2.64$ & $3.29$ & $20$ & $1{,}489$ & $1.32$ & $2.11$ \\
$k_{\max,0} = 0.10\,h\,\mathrm{Mpc}^{-1}$ & $1{,}330$ & $0.54$ & $1.62$ & $1.80$ & $10$ & $2{,}291$ & $0.80$ & $1.25$ \\
\hline\hline
\end{tabular}
\end{table}

\textbf{The main conclusions.} The cross-spectra add almost nothing to the SNR in every
variant: their share of $\mathrm{SNR}^2$ in the common volume always stays below $0.8\%$.
For example, treating the MegaMapper and LSST samples as fully disjoint
($f_\mathrm{sh} = 0$ in equation~\ref{eq:N12}) changes the SNR only from $1{,}064$ to
$1{,}067$. The multi-tracer improvement of $\sigma(A)$ over MegaMapper alone is
$11$--$16\%$ in all variants except those in the number of dishes and in $k_\mathrm{max}$,
and $8$--$20\%$ when these are included.

\textbf{Photo-$z$ leakage and bin width.} The leakage treatment matters for LSST, but not
for our conclusions. Without it (independent bins, as in most forecasts), the
common-volume SNR rises from $1{,}064$ to $1{,}102$, and the all-information SNR from
$1{,}929$ to $2{,}024$. This is because each thin bin then counts the same transverse LSST
modes again. The growth-rate gain changes only from $12\%$ to $14\%$. With the leakage
correction in place, changing the bin width tests the correction itself: narrower bins
leak more and discard more LSST information, and wider bins less. The common-volume
$\sigma(A)/A$ stays within $1.88$--$1.93\%$ for $\Delta z = 0.1$--$1.0$. The
all-information constraint varies more ($0.85$--$1.15\%$), because the SKA1-MID and LSST
cells at $z<2$ lose radial modes in thin bins. Restricted to $2\leq z\leq5$, it stays
within $1.32$--$1.41\%$ (fiducial $1.33\%$), so our high-redshift result does not depend
on the binning. MegaMapper alone is best constrained with $\Delta z = 0.2$
($\sigma(A)/A = 2.16\%$, against $2.21$--$2.28\%$ otherwise). We attribute this to two
opposite effects: thinner bins place more near-radial modes in the $k_\parallel = 0$
plane, and wider bins evaluate the whole bin at its central redshift.

\textbf{MegaMapper density.} The MegaMapper spectroscopic efficiency sets the absolute
errors. If every $m<24.5$ LBG were observed ($\epsilon_\mathrm{eff}=1$, i.e.\ the full
$n_\mathrm{LBG}$ of equation~\ref{eq:nLBG}), the common-volume amplitude error would fall
from $1.90\%$ to $1.71\%$, and the all-information one to $0.89\%$. The multi-tracer gain
would be similar ($13\%$).

\textbf{\HI\ noise and foregrounds.} The growth-rate gain relies on the near-radial \HI\
modes, so we test how sensitive it is to the \HI\ noise and foregrounds. With the 144
dishes of the AA$^*$ array, the gain in $\sigma(A)$ falls from $12\%$ to $11\%$. With only
the 80 SKA dishes, which is what the current receivers allow at $2\leq z\leq3$, it falls to
$8\%$ ($4$--$12\%$ per bin), and the all-information error at $2\leq z\leq5$ rises from
$1.33\%$ to $1.38\%$. We regard this as the realistic expectation for the next decade. Raising $k_\mathrm{fg}$ in equation~\eqref{eq:fg_exp} from
$5\times10^{-3}$ to $0.01$ ($0.02$)\,$h\,\mathrm{Mpc}^{-1}$, with the $k$-range of the galaxy
tracers unchanged, leaves the gain at $12\%$. SKA1-MID alone then changes from
$\sigma(A)/A = 74.6\%$ to $75.6\%$ ($97\%$). The gain therefore does not need the largest
radial scales. It is carried by modes with $k_\parallel$ of a few $\times10^{-2}$ and
above. In the MeerKAT detections, signal loss from foreground cleaning extends to similar
$k_\parallel$~\cite{Cunnington:2022uzo}, so a realistic treatment of cleaning could reduce
the gain further (Section~\ref{sec:limitations}).

\textbf{Nuisance priors.} Ten times broader priors leave the three-tracer common-volume
result unchanged. They raise the all-information error from $0.95\%$ to $1.03\%$, through
the $z<2$ cells (Section~\ref{sec:fsigma8}).

\textbf{Non-linear cutoff.} The absolute constraints depend mainly on $k_\mathrm{max}$.
Varying $k_{\max,0}$ between $0.06$ and $0.10\,h\,\mathrm{Mpc}^{-1}$ changes $\sigma(A)/A$
from $2.64\%$ to $1.62\%$ in the common volume, and from $1.32\%$ to $0.80\%$ for all
information. The multi-tracer gain is larger for the more conservative cutoff ($20\%$
against $10\%$), where MegaMapper alone constrains its nuisance terms less well.

\subsection{Comparison with an independent forecast}
\label{sec:crosscheck}

As a consistency check of our code, we compare our MegaMapper-only growth forecast with
that of Sailer et al.~\cite{Sailer:2021yzm}. They forecast fixed-shape $\sigma_8(z)$
constraints for MegaMapper with a one-loop Lagrangian perturbation theory model. They
marginalise over the linear and quadratic biases, three counterterms and three
stochastic terms, and integrate up to the non-linear scale $k_\mathrm{nl}(z)$ set by the
Zel'dovich displacement ($k_\mathrm{nl}\approx0.47\,h\,\mathrm{Mpc}^{-1}$ at $z\approx2.4$).
For a fixed shape and cosmology, their $\sigma(\sigma_8)/\sigma_8$ equals our
$\sigma(f\sigma_8)/f\sigma_8$. We adopt their redshift bins, sky fraction, $k$-range and
velocity dispersion. For the density we use our fiducial MegaMapper sample
(equation~\ref{eq:nMM}), which is how they characterise their own fiducial sample.
Table~\ref{tab:sailer} compares the results.

\begin{table}[!ht]
\centering
\caption{%
  Comparison of the MegaMapper-only growth forecast with Sailer et al.~\cite{Sailer:2021yzm}
  (fixed-shape $\sigma_8(z)$ constraints, their figure~11 without lensing, read from the
  figure to $\approx 0.1\%$). For fixed shape and cosmology, $\sigma(\sigma_8)/\sigma_8 =
  \sigma(f\sigma_8)/f\sigma_8$. Our calculation uses their redshift bins, $f_\mathrm{sky}=0.34$,
  $k_\mathrm{min} = \max(0.003\,h\,\mathrm{Mpc}^{-1}, 2\pi/V^{1/3})$,
  $k_\mathrm{max} = k_\mathrm{nl}(z)$, $\sigma_v = 100\,\mathrm{km\,s^{-1}}$ and our
  fiducial $\bar n_\mathrm{MM}$ (equation~\ref{eq:nMM}). ``Linear'': our model with
  $b\sigma_8$ and the shot noise free. ``ELM'': their extended linear model, marginalising
  over three counterterms and three stochastic terms. The last column is the linear model
  at our fiducial $k_\mathrm{max}(z)$. All errors in per cent.%
}
\label{tab:sailer}
\setlength{\tabcolsep}{7pt}
\renewcommand{\arraystretch}{1.25}
\small
\begin{tabular}{c c | c c | c | c}
\hline\hline
$z$ bin & $k_\mathrm{nl}\;[h\,\mathrm{Mpc}^{-1}]$ & Linear & ELM & Sailer et al. & Linear, $k_{\max}^\mathrm{fid}$ \\
\hline
$2.0$--$2.8$ & $0.47$ & $0.24$ & $0.62$ & $0.8$ & $0.56$ \\
$2.8$--$3.5$ & $0.57$ & $0.51$ & $1.24$ & $1.5$ & $0.87$ \\
$3.5$--$4.3$ & $0.67$ & $0.79$ & $1.83$ & $1.8$ & $1.15$ \\
$4.3$--$5.0$ & $0.77$ & $1.29$ & $2.89$ & $2.5$ & $1.74$ \\
\hline\hline
\end{tabular}
\end{table}

With only the bias and the shot noise free, our linear model at $k_\mathrm{nl}$ is more
optimistic than Sailer et al.\ by a factor of $1.9$--$3.3$. We then add their
extended-linear-model nuisance terms: counterterms
$(\alpha_0+\alpha_2\mu^2+\alpha_4\mu^4)(k/k_*)^2P_\mathrm{lin}$ and stochastic terms
$N_0+N_2(\mu k)^2+N_4(\mu k)^4$, which are partly degenerate with the $\mu^2$ dependence
of redshift-space distortions. Our errors are then between $0.8$ and $1.2$ times theirs.
The remaining differences change sign between low and high redshift. They are of the
size we expect from the one-loop terms that we leave out, and from the approximate number
density at $z>3$.

We stress that this is a consistency check rather than a validation. It shows that our
code gives errors of the right size once the same freedom is allowed. It also shows how
optimistic linear modelling is at high $k$. For this reason, our fiducial analysis
includes the same nuisance terms for every tracer (equation~\ref{eq:Pfs8}), uses a much
more conservative $k_\mathrm{max}$ (last column of Table~\ref{tab:sailer}), and also
marginalises over the AP parameters. Its absolute errors are therefore larger than those
of Sailer et al.

\subsection{Modelling limitations}
\label{sec:limitations}

Our forecasts rely on several simplifications that are common in multi-tracer
forecasts. We make our claims with these caveats in mind, and state each one here with
an estimate of its impact and what would remove it.

\textbf{Perturbative model.} We use linear theory with the Gaussian Fingers-of-God factor
of equation~\eqref{eq:fog} up to $k_\mathrm{max}\approx0.09$--$0.27\,h\,\mathrm{Mpc}^{-1}$
($0.17$--$0.20\,h\,\mathrm{Mpc}^{-1}$ in the common volume). We marginalise over the
counterterms and stochastic terms of the extended linear model, but include no one-loop
terms or non-linear bias. With matched assumptions, this model gives errors within $25\%$
of a one-loop forecast (Section~\ref{sec:crosscheck}). A one-loop model of all six spectra
would remove this caveat.

\textbf{Covariance.} The covariance is Gaussian, and we neglect super-sample covariance and
all correlations between cells. For LSST, we treat the galaxies that scatter between
redshift bins as uncorrelated noise (equation~\ref{eq:Nleak}). This discards the cross-bin
correlations, so it errs on the conservative side for LSST.

\textbf{Photometric sample.} We assume Gaussian LSST photo-$z$ errors with
$\sigma_{z,0}=0.05$ and no catastrophic outliers, and we extrapolate the SRD lens $n(z)$
to $z>2$. We also treat LSST through its
three-dimensional power spectrum in thin cells, rather than through tomographic angular
spectra with a full cross-bin covariance. Since LSST contributes only its $k_\parallel = 0$
modes at $z>2$, and adds little to any of our results, a full tomographic treatment would
not change our conclusions. It would, however, recover some of the LSST information that
the leakage correction discards. Catastrophic outliers would reduce LSST's small role
further.

\textbf{Single-dish \HI\ systematics.} We give the \HI\ map no shot noise and assume the
brightness temperature is known. Simulations predict a small but non-zero \HI\ shot
noise at these redshifts~\cite{Castorina:2016bfm, Villaescusa-Navarro:2018vsg}. It would
add to the thermal noise of $P_{33}$, in the same way as a modest reduction in the number
of dishes. In practice, $\bar T_\mathrm{HI}$ is degenerate with
$b_\mathrm{HI}$ and is absorbed into $b_3\sigma_8$, which we already marginalise. More
importantly, the growth-rate gain of Section~\ref{sec:fsigma8} relies on near-radial \HI\
modes with $k_\parallel \sim 0.02$--$0.2\,h\,\mathrm{Mpc}^{-1}$, and these are the modes that
the main single-dish systematics affect. Two effects matter most.
\begin{enumerate}[label=(\roman*)]
    \item \emph{$1/f$ noise.} Instrumental gain fluctuations that are correlated across
    frequency mostly add power at small $k_\parallel$. Their uncorrelated part, however,
    adds noise on all radial scales. For SKA-like scan strategies, the size of this excess
    depends on the knee frequency and spectral correlation of the
    receivers~\cite{Harper:2017gwr, Chen:2019jms}.
    \item \emph{Foreground-cleaning signal loss.} Blind foreground cleaning (for example
    principal component analysis) removes some of the \HI\ signal along with the
    foregrounds. The loss is largest at small $k_\parallel$, but it extends to higher
    $k_\parallel$ when the frequency-dependent primary beam couples foreground structure
    into the spectral direction. It has to be corrected with a transfer function calibrated
    on mock data, as in the MeerKAT detections in cross-correlation with
    galaxies~\cite{Cunnington:2020wdu, Spinelli:2021emp, Cunnington:2022uzo}.
\end{enumerate}
Our filter of equation~\eqref{eq:fg_exp} models neither effect. Its insensitivity to
$k_\mathrm{fg}$ up to $0.02\,h\,\mathrm{Mpc}^{-1}$ (Section~\ref{sec:robustness}) shows that
the gain does not need the largest radial scales. We have not tested harsher cuts,
which would remove part of the range that carries the gain. However, extra noise or signal loss on the modes with
$k_\parallel \gtrsim 0.02\,h\,\mathrm{Mpc}^{-1}$ would reduce the gain roughly in proportion
to the lost \HI\ signal-to-noise. The AA$^*$ and 80-dish variants of Table~\ref{tab:robust},
which raise the thermal noise by factors of $1.4$ and $2.5$, give an idea of the size of
this effect: the gain falls from $12\%$ to $11\%$ and $8\%$. Because the gain comes from
the MegaMapper$\times$\HI\ cross-spectrum, additive systematics that are uncorrelated with
the galaxies enter only through the \HI\ auto-spectrum in the covariance. Calibration
errors and signal loss enter both. Simulations of single-dish data with these effects
would be the natural next test.

\textbf{Survey specifications.} Footprints, overlaps, observing time and number densities
follow the published survey designs where these exist
(MegaMapper~\cite{Schlegel:2022vrv, Ferraro:2019uce, Sailer:2021yzm},
LSST~\cite{LSST:2008ijt, LSSTDarkEnergyScience:2018jkl}, and the SKA1-MID Band\,1 wide
survey of $20{,}000\,\mathrm{deg}^2$ in $10{,}000$\,h~\cite{SKA:2018ckk}). The pairwise
footprint overlaps are not yet defined, but Table~\ref{tab:robust} shows that our
conclusions do not depend on them.

\section{Discussion}
\label{sec:discussion}

\subsection{Overall performance of the three-tracer combination}
\label{sec:discussion_overall}

In their common volume, MegaMapper, LSST and SKA1-MID Band\,1 together reach an SNR of
$\approx1{,}064$ over $2 \leq z \leq 3$, and measure $f\sigma_8$ to $\approx3.5$--$5.5\%$ per
$\Delta z = 0.2$ bin (Tables~\ref{tab:snr} and~\ref{tab:fsigma8}). The two figures of merit
behave differently. The SNR is essentially that of MegaMapper alone: the full data vector
improves on the auto-spectra by at most $0.8\%$ in $\mathrm{SNR}^2$. The growth-rate
constraint, by contrast, improves on MegaMapper alone by $8$--$16\%$ per bin ($4$--$12\%$
with 80 SKA dishes), almost entirely through the MegaMapper$\times$SKA1-MID
cross-spectrum. Both statements hold for every variant we tested in
Section~\ref{sec:robustness}. In this section we explain why,
and what this means for future surveys.

\subsection{Why does the growth rate gain when the SNR does not?}
\label{sec:info_budget}

A multi-tracer analysis beats sample variance only if at least two tracers measure the
same Fourier modes with a high signal-to-noise ratio, and respond differently to the
parameter of interest~\cite{McDonald:2008sh}. In our combination, each tracer is confined
to a different part of the $(k_\perp, k_\parallel)$ plane (Figure~\ref{fig:kspace}).
\begin{enumerate}[label=(\roman*)]
    \item \emph{LSST} loses the line-of-sight modes to its photo-$z$ scatter. Its signal
    fraction $P_{aa}/(P_{aa}+N_{aa})$ at $z=2.5$ exceeds $0.5$ only for
    $k_\parallel \lesssim 0.015\,h\,\mathrm{Mpc}^{-1}$. These near-transverse modes carry no
    redshift-space distortion signal.
    \item \emph{SKA1-MID} loses the transverse modes to its beam. Its signal fraction
    exceeds $0.5$ only for $k_\perp \lesssim 0.017\,h\,\mathrm{Mpc}^{-1}$ and
    $0.003\,h\,\mathrm{Mpc}^{-1} \lesssim k_\parallel \lesssim k_\mathrm{max}$, i.e.\ between
    the foreground filter and the non-linear cutoff.
    \item \emph{MegaMapper}, with spectroscopic redshifts and $\bar n P \approx 4$--$6$ at
    $k=0.1\,h\,\mathrm{Mpc}^{-1}$, sees all orientations. Its signal fraction exceeds $0.9$
    for $k \lesssim 0.05$ (transverse) to $0.08\,h\,\mathrm{Mpc}^{-1}$ (radial), and $0.8$ up
    to $k\approx0.1$--$0.13\,h\,\mathrm{Mpc}^{-1}$.
\end{enumerate}
Two reasons follow from this picture.

\textbf{The amplitude is already measured.} For the amplitude of the power spectra, which
the SNR measures, this geometry leaves little room for a gain. The cross-spectrum
$P_{12}$ is large, but on the modes where it is non-zero MegaMapper already measures the
field almost perfectly. The shared galaxies also make the noise of the two samples partly
correlated. $P_{13}$ and $P_{23}$ are suppressed by the beam, as two-tracer studies of
single-dish intensity maps also found~\cite{Viljoen:2020efi, Kopana:2024qqq}.

\textbf{The nuisance terms are not.} For the growth rate, the near-radial modes that
SKA1-MID measures are exactly where the redshift-space signal is largest, and where the
MegaMapper nuisance terms are most degenerate with it. Even the narrow set of modes that
survives the beam is therefore valuable. Through $P_{13}$ and $P_{33}$, it measures the
MegaMapper redshift-space distortions with a different weighting of the MegaMapper
counterterms, and without its auto-stochastic terms. The gain is therefore a two-tracer
effect, MegaMapper$\times$SKA1-MID, to which LSST adds little.

This also tells us what would produce a larger gain at $z\sim2$--$3$:
\begin{enumerate}[label=(\roman*)]
    \item 21\,cm observations that resolve transverse modes, such as interferometric
    intensity mapping with HIRAX- or PUMA-like arrays~\cite{Kopana:2023uew}. These would
    extend the MegaMapper$\times$\HI\ overlap to all orientations.
    \item A second dense spectroscopic tracer, such as Lyman-$\alpha$
    emitters~\cite{Ebina:2024zbh}.
    \item Parameters to which differently biased tracers respond differently on large
    scales, such as local primordial non-Gaussianity.
\end{enumerate}

\subsection{Comparison with two-tracer forecasts}

The covariance of Section~\ref{sec:fisher} applies to any three tracers. For the present
surveys, it shows which pairs carry the information. $P_{12}$ dominates the
cross-correlation SNR, while $P_{13}$, although suppressed by the beam, carries most of
the growth-rate gain (Table~\ref{tab:gain}). An analysis of MegaMapper and SKA1-MID alone
would therefore capture most of the benefit of the full combination. The main
differences from earlier two-tracer forecasts are as follows.
\begin{enumerate}[label=(\roman*)]
    \item Kopana et al.~\cite{Kopana:2023uew, Kopana:2024qqq} combined LBGs or photometric
    galaxies with 21\,cm intensity maps to constrain $\fNL$. We target the growth rate,
    marginalise over the AP parameters and the nuisance terms of the extended linear
    model, and add the third tracer.
    \item Dlamini et al.~\cite{Dlamini:2023afk} found that pairs of SKAO-like and DESI-like
    samples at low redshift improve the growth-rate constraint by $\sim40$--$60\%$ on
    linear scales. At $2\leq z\leq3$, the single-dish beam is more than ten times wider in
    comoving units, and the gain here is smaller ($8$--$16\%$). It also arises only through
    the nuisance terms.
    \item We split the observed volume in sky and redshift, rather than restricting the
    forecast to the overlap. This gives the largest improvement here. It raises the SNR by
    a factor of $\approx1.81$ and improves the $f\sigma_8$ amplitude constraint from
    $1.90\%$ to $0.95\%$. However, this improvement comes from the extra volume, not from
    cross-correlations, which change the all-information constraint by only $4\%$.
\end{enumerate}

\subsection{Implications for future surveys}

Our results show which survey combinations at $z\sim2$--$3$ could achieve a larger
multi-tracer gain. Interferometric 21\,cm arrays such as HIRAX ($z\sim0.8$--$2.5$) and PUMA
($z\sim0.3$--$6$) resolve the transverse modes that the single-dish beam removes. Their
\HI\ maps would therefore overlap with the modes that a spectroscopic LBG sample measures
at high signal-to-noise~\cite{Crichton:2021hlc, PUMA:2019jwd, Kopana:2023uew}. A second
dense spectroscopic tracer at the same redshifts, such as Lyman-$\alpha$ emitters observed
alongside LBGs~\cite{Ebina:2024zbh}, would also share modes with MegaMapper, as the
multiple tracers of DESI already do at lower redshift~\cite{DESI:2025fxa}. Finally, local
primordial non-Gaussianity relies on the largest scales, where tracers with different
biases respond differently. It is the main science case of all-sky surveys such as
SPHEREx~\cite{SPHEREx:2018xfm}. The multi-tracer covariance and the sky$\times$redshift
decomposition used here apply directly to these cases.

\section{Conclusion}
\label{sec:conclusion}

We have forecast what three very different surveys of the $z\sim2$--$3$ Universe can
measure together: MegaMapper LBG spectroscopy, LSST photometric galaxies and SKA1-MID
Band\,1 single-dish intensity mapping. We used the standard Gaussian multi-tracer
covariance, with the transfer function of each survey, the cross shot noise of the
shared galaxies, the leakage of photometric galaxies between redshift bins, and a
decomposition of the observed volume in sky and redshift. The densities and biases of the
two galaxy samples are consistent with the MegaMapper LBGs being a subset of the LSST
sample. This is a forecast with linear theory and a Gaussian covariance. Its aim is to show
where the information lies, and why. Our main conclusions are:
\begin{enumerate}[label=(\roman*)]
    \item \textbf{The cross-spectra add almost no signal-to-noise.} In the
    $10{,}000\,\mathrm{deg}^2$ common footprint at $2 \leq z \leq 3$, the SNR is
    $\approx1{,}064$, and the cross-spectra add at most $0.8\%$ to $\mathrm{SNR}^2$
    (Table~\ref{tab:snr}). The three tracers measure largely different Fourier modes:
    MegaMapper sees most modes, photo-$z$ damping restricts LSST to near-transverse modes,
    and the single-dish beam ($\theta_b\approx2.9$--$3.9^{\circ}$) restricts SKA1-MID to
    near-radial ones (Figure~\ref{fig:kspace}).
    \item \textbf{The growth rate still benefits.} After marginalising over the biases, the
    AP parameters, the noise amplitudes and the counterterms and stochastic terms, the
    three tracers measure $f\sigma_8$ to $3.5$--$5.5\%$ per $\Delta z = 0.2$ bin. This is
    $8$--$16\%$ better than MegaMapper alone ($\sigma(A)/A = 1.90\%$ against $2.16\%$;
    Table~\ref{tab:fsigma8}) with the full SKA1-MID array. With the 80 SKA dishes that
    can observe at $2\leq z\leq3$, the gain is $4$--$12\%$ per bin ($8\%$ in $\sigma(A)$).
    \item \textbf{The gain comes from MegaMapper$\times$\HI.} On near-radial modes, the
    cross-spectrum weights the redshift-space signal and the MegaMapper counterterms
    differently from the MegaMapper auto-spectrum, and contains none of its auto-stochastic
    terms. This breaks the degeneracy between the redshift-space distortions and the
    MegaMapper nuisance terms. LSST contributes little (Table~\ref{tab:gain}).
    \item \textbf{The full volume helps more than the cross-correlations.} Using every
    cell raises the SNR to $\approx1{,}929$ over $0 \leq z \leq 5$, and constrains the
    amplitude of $f\sigma_8(z)$ to $0.95\%$. Restricted to $2\leq z\leq5$, which does not
    depend on the nuisance priors, it gives $1.33\%$, against $1.48\%$ for MegaMapper alone
    and $1.90\%$ in the common volume. Most of this improvement comes from volume, not from
    cross-correlations.
    \item \textbf{The results are robust.} They hold for all the shared-galaxy fractions,
    SKA1-MID areas, footprint overlaps, Fingers-of-God dispersions, bin widths and leakage
    treatments that we tested, and for $k_\mathrm{fg}$ up to $0.02\,h\,\mathrm{Mpc}^{-1}$
    (Table~\ref{tab:robust}). The growth-rate gain survives free cross-stochastic terms.
    Its size depends on the \HI\ noise on modes with $k_\parallel$ of a few
    $\times10^{-2}\,h\,\mathrm{Mpc}^{-1}$, so single-dish $1/f$ noise and
    foreground-cleaning signal loss could reduce it further. The absolute errors depend mainly on the non-linear cutoff and the
    MegaMapper efficiency. With matched assumptions, our MegaMapper-only errors are
    $0.8$--$1.2$ times those of the one-loop forecast of Sailer et
    al.~\cite{Sailer:2021yzm}.
\end{enumerate}

\subsection*{Future work}

A larger multi-tracer gain at $z\sim2$--$3$ would need interferometric 21\,cm observations
or a second dense spectroscopic tracer. The bias ordering of
equation~\eqref{eq:bias_ordering}, $b_{\mathrm{HI}}<b_{\mathrm{LSST}}<b_{\mathrm{LBG}}$
(values $1.23$--$1.66$, $2.28$--$3.01$ and $2.79$--$4.16$), is favourable for constraints
on local primordial non-Gaussianity from the largest scales. We will study these in a
companion paper, together with a full cosmological-parameter forecast with a free shape
of the power spectrum. We also plan to test the forecasts with mock catalogues and
end-to-end simulations under realistic systematics, in particular single-dish $1/f$ noise
and foreground-cleaning signal loss on the near-radial \HI\ modes. Finally, we will extend
the analysis to non-linear scales and to interferometric 21\,cm surveys.

\section*{Data availability}

The forecasting pipeline used in this work, including the sky $\times$ redshift
decomposition, the Fisher analysis, the robustness tests and the comparison with
ref.~\cite{Sailer:2021yzm}, is available from the corresponding author on reasonable
request, and will be made publicly available upon publication.
\newpage
\section*{Acknowledgements}

I am grateful to Dr.\ Bikash Dinda, Dr.\ Stefano Camera, Dr.\ Mario Ballardini and
Dr.\ Sheean Jolicoeur for their valuable comments and guidance throughout this work,
and to Prof.\ Roy Maartens, Dr.\ S\^ecloka Lazare Guedezounme and Mr.\ Federico Montano
for many stimulating discussions that contributed substantially to this research. I thank
the Astronomy Division of the Department of Mathematical Sciences at the University of
South Africa (UNISA), where this work was carried out, for its support, and the South
African Radio Astronomy Observatory (SARAO) for financial support. I also thank
Prof.\ D.~J.\ Pisano for financial support through his South African Research Chairs
Initiative (SARChI) chair during my stay at the Department of Astronomy, University of
Cape Town, where I began working on this project.

\section*{Tool use}

\textbf{Software.} We computed the linear matter power spectrum and the fiducial growth
history with the Boltzmann code CLASS~\cite{Lesgourgues:2011re, Blas:2011rf}. The
forecasting pipeline is written in Python and uses NumPy~\cite{Harris:2020xlr} and
SciPy~\cite{Virtanen:2019joe} for the numerical work. All figures were made with
Matplotlib~\cite{Hunter:2007ouj}. The manuscript was prepared in \LaTeX\ on Overleaf.

\textbf{AI.} We used Grammarly to check the grammar and spelling of the manuscript. We
used Claude (Anthropic), an AI assistant, to help update and debug the Python
forecasting pipeline, including the Fisher analysis and the plotting scripts, and to
check derivations and results against the text. The author reviewed and tested all
AI-assisted code and checks, and takes full responsibility for the content of this
paper.
\newpage
\appendix
\section{Three-tracer Gaussian covariance}
\label{app:cov}

For reference, equation~\eqref{eq:cov_general} gives the variances~\cite{White:2008jy,
Abramo:2011ph, Karagiannis:2023lsj}
\begin{align}
\mathrm{Cov}\left[\tilde{P}_{aa}, \tilde{P}_{aa}\right] &= 2 \tilde{P}_{aa}^2, \label{eq:cov1} \\
\mathrm{Cov}\left[\tilde{P}_{ab}, \tilde{P}_{ab}\right] &= \tilde{P}_{ab}^2 + \tilde{P}_{aa} \tilde{P}_{bb}, \quad (a \neq b), \label{eq:cov2}
\end{align}
and the covariances
\begin{align}
\mathrm{Cov}\left[\tilde{P}_{aa}, \tilde{P}_{bc}\right] &= 2 \tilde{P}_{ab} \tilde{P}_{ac}, \label{eq:cov4} \\
\mathrm{Cov}\left[\tilde{P}_{ab}, \tilde{P}_{ac}\right] &= \tilde{P}_{ab} \tilde{P}_{ac} + \tilde{P}_{aa} \tilde{P}_{bc}, \label{eq:cov5} \\
\mathrm{Cov}\left[\tilde{P}_{aa}, \tilde{P}_{ab}\right] &= 2 \tilde{P}_{ab} \tilde{P}_{aa}, \label{eq:cov6}
\end{align}
where different letters denote different tracers. Equations~\eqref{eq:cov1}
and~\eqref{eq:cov2} are the variances of the auto- and cross-spectra, and
equations~\eqref{eq:cov4}--\eqref{eq:cov6} their covariances. Applying them to the data
vector of equation~\eqref{eq:datavec} gives the $[6\times6]$ covariance matrix
\begin{equation}
\label{eq:cov_explicit}
\mathbf{C} = \frac{\delta_{k_i k_j}}{N_{\mathrm{modes}}}
\begin{pmatrix}
2\tilde{P}_{11}^2 & 2\tilde{P}_{11}\tilde{P}_{12} & 2\tilde{P}_{11}\tilde{P}_{13} & 2\tilde{P}_{12}^2 & 2\tilde{P}_{12}\tilde{P}_{13} & 2\tilde{P}_{13}^2 \\
2\tilde{P}_{11}\tilde{P}_{12} & \tilde{P}_{12}^2 + \tilde{P}_{11}\tilde{P}_{22} & \tilde{P}_{12}\tilde{P}_{13} + \tilde{P}_{11}\tilde{P}_{23} & 2\tilde{P}_{12}\tilde{P}_{22} & \tilde{P}_{12}\tilde{P}_{23} + \tilde{P}_{22}\tilde{P}_{13} & 2\tilde{P}_{13}\tilde{P}_{23} \\
2\tilde{P}_{11}\tilde{P}_{13} & \tilde{P}_{12}\tilde{P}_{13} + \tilde{P}_{11}\tilde{P}_{23} & \tilde{P}_{13}^2 + \tilde{P}_{11}\tilde{P}_{33} & 2\tilde{P}_{12}\tilde{P}_{23} & \tilde{P}_{13}\tilde{P}_{23} + \tilde{P}_{33}\tilde{P}_{12} & 2\tilde{P}_{13}\tilde{P}_{33} \\
2\tilde{P}_{12}^2 & 2\tilde{P}_{12}\tilde{P}_{22} & 2\tilde{P}_{12}\tilde{P}_{23} & 2\tilde{P}_{22}^2 & 2\tilde{P}_{22}\tilde{P}_{23} & 2\tilde{P}_{23}^2 \\
2\tilde{P}_{12}\tilde{P}_{13} & \tilde{P}_{12}\tilde{P}_{23} + \tilde{P}_{22}\tilde{P}_{13} & \tilde{P}_{13}\tilde{P}_{23} + \tilde{P}_{33}\tilde{P}_{12} & 2\tilde{P}_{22}\tilde{P}_{23} & \tilde{P}_{23}^2 + \tilde{P}_{22}\tilde{P}_{33} & 2\tilde{P}_{23}\tilde{P}_{33} \\
2\tilde{P}_{13}^2 & 2\tilde{P}_{13}\tilde{P}_{23} & 2\tilde{P}_{13}\tilde{P}_{33} & 2\tilde{P}_{23}^2 & 2\tilde{P}_{23}\tilde{P}_{33} & 2\tilde{P}_{33}^2
\end{pmatrix}
\end{equation}

\clearpage
\bibliographystyle{JHEP}
\bibliography{reference_library}

\end{document}